\documentclass[sigconf,nonacm]{acmart}

\usepackage{pvldb-draft}

\usepackage{balance}

\usepackage{amsmath}
\usepackage[linesnumbered,ruled,vlined]{algorithm2e}
\SetKwProg{Proc}{Procedure}{}{}

\usepackage{booktabs}
\usepackage{placeins}
\usepackage{microtype}
\DisableLigatures[q,Q]{encoding = *, family = *}
\newcommand{\Rset}{\mathcal{R}}
\newcommand{\Kset}{\mathcal{K}}

\newcommand{\NN}{\operatorname{NN}}
\newcommand{\norm}[1]{\lVert #1\rVert_2}
\newcommand{\PDG}{\textsc{PDG}}
\newcommand{\BMRC}{\textsc{BMRC}}

\newtheorem{theorem}{Theorem}[section]
\newtheorem{corollary}{Corollary}[section]
\newtheorem{lemma}{Lemma}[section]
\newtheorem{proposition}{Proposition}[section]
\newtheorem{example}{Example}

\begin{document}
\title[PDG: A Power-Distance Navigation Graph for Approximate RkNN Search]{PDG: A Power-Distance Navigation Graph for High-Dimensional Approximate Reverse \texorpdfstring{$k$}{k}-Nearest Neighbor Search}
\author{Siyuan Liang}
\affiliation{\institution{Beijing Institute of Technology}\city{Beijing}\country{China}}
\email{lsy2004bit@126.com}

\author{Zhiqiu Zou}
\affiliation{\institution{Beijing Institute of Technology}\city{Beijing}\country{China}}
\email{fall@bit.edu.cn}

\author{Rong-Hua Li}
\affiliation{\institution{Beijing Institute of Technology}\city{Beijing}\country{China}}
\email{lironghuabit@126.com}

\author{Qiangqiang Dai}
\affiliation{\institution{Beijing Institute of Technology}\city{Beijing}\country{China}}
\email{qiangd66@gmail.com}

\author{Hongchao Qin}
\affiliation{\institution{Beijing Institute of Technology}\city{Beijing}\country{China}}
\email{hcqin@bit.edu.cn}

\author{Guoren Wang}
\affiliation{\institution{Beijing Institute of Technology}\city{Beijing}\country{China}}
\email{wanggrbit@126.com}

\begin{abstract}

Reverse $k$-nearest neighbor (R$k$NN) search is an important operation in vector data retrieval.
Given a set of vectors, an R$k$NN query specifies a query vector and a positive integer $k$, and retrieves all data vectors that include the query among their $k$ nearest neighbors.
Existing methods for high-dimensional approximate R$k$NN search rely on Euclidean proximity search, which is ineffective at identifying distant reverse nearest neighbors with large radii.
To achieve high recall, these methods either incur prohibitive online verification costs or require heavy auxiliary index structures.
To address this dilemma, we navigate directly by power distance, jointly capturing both geometric distance and each object's $k$-NN radius.
We establish a theory of power-distance navigation in the original Euclidean space and derive a geometric bound on local minima that is independent of $k$.
This provides a theoretical foundation for supporting varying-$k$ queries with a single original-space graph.
Based on this analysis, we propose \PDG{} (Power-Distance Navigation Graph), a compact single-graph index that combines a reverse-before-prune graph with bounded-error radius compression.
We also develop efficient algorithms for index construction, query processing, and dynamic maintenance.
Extensive experiments on seven real-world datasets show that \PDG{} achieves significantly higher query performance with substantially lower auxiliary memory overhead than state-of-the-art methods.
\PDG{} also supports accurate dynamic updates and exhibits linear scaling in index space and construction time.


\end{abstract}

\maketitle
\vldbtopmatter

\section{Introduction}\label{sec:intro}

Nearest neighbor search in high-dimensional Euclidean space underpins many applications, including information retrieval, recommender systems, and vector databases~\cite{pan2024,wang2021}.
Due to the curse of dimensionality, exact search is prohibitively expensive on large datasets.
Approximate nearest neighbor (ANN) search addresses this bottleneck by achieving orders-of-magnitude faster queries at the cost of a small loss in accuracy~\cite{aumuller2020,wang2021}.

Various ANN indexing techniques have been proposed, including tree-based, hashing-based, quantization-based, and graph-based methods~\cite{pan2024,wang2021}.
Among them, graph-based indexes have demonstrated superior query efficiency at high accuracy~\cite{aumuller2020,wang2021}.
These indexes represent data objects as vertices, connect nearby ones by edges, and process queries using best-first beam search.
Representative methods, such as HNSW~\cite{malkov2020}, NSG~\cite{fu2019}, and Vamana~\cite{diskann2019}, employ relative-neighborhood pruning strategies to improve graph navigability.
The Monotonic Relative Neighborhood Graph (MRNG)~\cite{fu2019} formalizes this general pruning principle, as discussed in Section~\ref{sec:bg}.

Beyond standard forward $k$-nearest neighbor ($k$NN) search, many applications also require reverse $k$-nearest neighbor (R$k$NN) search, which retrieves all data objects that include a given query vector among their $k$ nearest neighbors~\cite{cheema2011,korn2000}.
For example, in a multimedia or e-commerce catalog, each item often maintains a list of its $k$ most similar items.
When a new item is added, an R$k$NN query identifies all existing items whose lists should be updated to include it.
In practice, different tasks require different values of $k$, such as a small $k$ for recommendation displays and a larger $k$ for candidate retrieval.
Items are also continuously added and removed.
R$k$NN search also supports outlier detection and density-based clustering in high-dimensional spaces, where the number of reverse neighbors serves as an indicator of local data density~\cite{bryant2018}.
Unlike forward $k$NN search, where $k$ fixes the output size, $k$ determines each object's neighborhood radius in R$k$NN search.
As a result, the answer set can be empty or contain far more than $k$ objects.

Classical spatial R$k$NN methods, including RdNN-tree~\cite{yang2001}, TPL~\cite{tao2004}, and Influence Zones~\cite{cheema2011}, rely on geometric pruning and degrade severely in high-dimensional spaces.
To handle high-dimensional data, one line of work adopts a filter-and-verify paradigm based on original-space search.
SFT~\cite{singh2003} and RDT~\cite{casanova2017} retrieve candidates near the query and verify them via online forward $k$NN searches or dimensional tests.
Similarly, HAMG~\cite{song2024} uses a hierarchical graph to prune candidates within bounded hops before verification.
Although these methods keep auxiliary memory modest, repeated online verification incurs prohibitive query latency, especially at high recall.

Another line of work avoids expensive online $k$NN searches for verification by pairing proximity graphs with precomputed reverse neighborhoods.
In particular, HRNN~\cite{xia2026} combines an original-space HNSW index with an ordered approximate $k$NN graph and explicit reverse lists up to a maximum rank $K$.
At query time, it retrieves nearby objects as proxies via HNSW, scans their reverse lists up to a rank cutoff, and checks candidates using precomputed radii.
Although this approach improves static query efficiency, storing both the ordered $k$NN graph and $O(nK)$ reverse-list entries for a dataset of $n$ objects incurs heavy auxiliary memory overhead.
Moreover, maintaining these explicit reverse lists alongside the ranked $k$NN graph is costly under dynamic updates: HRNN handles insertions and lazy deletions in separate phases without supporting interleaved updates, and deletions rebuild the reverse lists while leaving incomplete neighbor lists until reconstruction~\cite{xia2026}.

The root cause of this dilemma is the mismatch between search guidance and reverse-neighbor membership.
Existing high-dimensional methods rely on Euclidean proximity search, yet Euclidean distance alone is insufficient to identify reverse nearest neighbors, as illustrated in Fig.~\ref{fig:lifting}(a).
An object is a reverse neighbor of a query if and only if its distance to the query does not exceed its own $k$-NN radius.
However, $k$-NN radii vary widely across objects and with $k$.
A nearby object with a small radius may therefore not be an answer, whereas a distant one with a large radius may be.


To overcome this mismatch, we adopt power distance as the navigation score.
For each object, its power distance is the squared Euclidean distance to the query minus its squared $k$-NN radius~\cite{aurenhammer1987,levy2015}.
Under this formulation, an object is a reverse neighbor if and only if its power distance is less than or equal to zero.
This directly aligns search guidance with the query condition.
For a fixed $k$, classical Euclidean lifting reduces power-distance search to equal-radius range search in one higher dimension.
However, because the lifted coordinates change with $k$, this reduction ties the lifted geometry and graph topology to a single $k$.

To avoid $k$-specific lifting, we establish a theory of power-distance navigation directly in the original Euclidean space.
Specifically, we show that for all supported ranks ($k \le K$), exact power distances are simply the ranked values of a single shared family of affine functions.
This shared structure guarantees that the power distance decreases steadily toward the query for every $k$.
From this property, we derive a $k$-independent geometric bound on local minima over a single original-space graph.
This bound also extends to bounded radius errors with an explicit error term.
Finally, we prove a reverse $K$-NN inclusion property that provides theoretical guidance for reaching distant large-radius answers from dense clusters.

Building on this theory, we propose \PDG{} (\emph{Power-Distance Navigation Graph}), a compact single-graph index.
Conventional prune-then-reverse graph construction often discards edges needed to reach distant large-radius answers from dense clusters.
Guided by reverse $K$-NN inclusion, \PDG{} adopts a \emph{reverse-before-prune} strategy that merges forward and reverse candidates before pruning to retain such escape edges (Fig.~\ref{fig:nav_res}).
Removing explicit reverse lists also makes the $O(nK)$ squared-radius table the dominant memory cost.
Compressing this table requires tight error control while preserving fast random access during graph traversal.
Exploiting radius monotonicity and the error tolerance of power-distance navigation, we design \emph{Bounded Monotonic Radius Compression} (\BMRC{}).
\BMRC{} combines log-spaced segment endpoints with low-bit encoding, storing each object's radii in an independent record with deterministic two-sided bounds and $O(1)$ decoding.

At query time, \PDG{} executes a single power-distance traversal using \BMRC{}-decoded radii to identify reverse neighbors.
Since R$k$NN answer sets can exceed the search beam width, it expands all discovered answers regardless of this limit.
An insertion or deletion can only change the radii of existing objects in the reverse $K$-NN set of the updated object.
\PDG{} therefore reuses power-distance search to locate affected objects under insertions and deletions in any order, without relying on explicit reverse lists.
Because each \BMRC{} record is independent, \PDG{} refreshes affected radii locally without rebuilding the index.
Our main contributions are as follows.

\smallskip\noindent\textbf{Principled Theoretical Analysis.}
We analyze exact $k$-NN power-distance fields directly in the original Euclidean space.
We prove that for all supported ranks, exact power distances share the same affine structure and decrease steadily toward the query, yielding a $k$-independent, error-tolerant navigation bound on a single graph.
We further establish a reverse $K$-NN inclusion property that explains how to reach distant large-radius answers from dense clusters.

\smallskip\noindent\textbf{Compact Index Design.}
Guided by our theory, we design \PDG{}, a compact single-graph index without explicit reverse lists.
Its reverse-before-prune construction retains escape edges toward distant answers on one original-space proximity graph.
To compress the squared-radius table, we propose Bounded Monotonic Radius Compression (\BMRC{}).
\BMRC{} stores each object's radii in an independent record with deterministic two-sided bounds and $O(1)$ decoding.

\smallskip\noindent\textbf{Efficient Index Algorithms.}
We develop a single-stage power-distance search over \BMRC{} bounds that unifies traversal, boundary checking, and unbounded answer expansion.
By reusing this search with local radius refreshes, \PDG{} also supports sequential interleaved insertions and logical deletions.

\smallskip\noindent\textbf{Extensive Experiments.}
We evaluate \PDG{} against state-of-the-art R$k$NN baselines on seven real-world datasets up to $10\text{M}$ vectors.
\PDG{} delivers substantially higher query throughput: on SIFT1M, it outperforms HRNN~\cite{xia2026} by $2.2\times$ at $95\%$ recall and $2.7\times$ at $99\%$ recall, with speedups reaching $9.3\times$ on high-dimensional text embeddings and up to $2.9\times$ on varying-$k$ workloads, while surpassing filter-and-verify baselines by one to three orders of magnitude.
Meanwhile, \PDG{} reduces persistent auxiliary memory by $3.8\times$--$5.1\times$ relative to HRNN (e.g., $273$\,MB vs.\ $1.19$\,GB on SIFT1M) and builds $10\times$--$39\times$ faster than HAMG.
Finally, \PDG{} sustains high accuracy under heavy deletions and $160{,}000$ interleaved updates where HRNN degrades sharply, and scales linearly to $10\text{M}$ vectors.
\section{Preliminaries}\label{sec:bg}

Let $X$ be a dataset of $n$ objects, where each object $x \in X$ is a $d$-dimensional vector in Euclidean space.
We measure the distance between two vectors $x$ and $y$ by the Euclidean distance $\norm{x-y}$.

\smallskip\noindent\textbf{Reverse $k$-NN Search.}
Given a dataset $X$, an R$k$NN query takes a query vector $q$ and a rank $k$ from the supported range $\Kset = \{1,\dots,K\}$.
For each object $x \in X$, its $k$-NN radius $r_k^*(x)$ is the distance to its $k$-th nearest neighbor among the remaining objects in $X$.
The query returns the reverse neighbor set $\Rset_k(q)$, consisting of all objects in $X$ whose distance to $q$ is at most $r_k^*(x)$.
Objects whose distance to $q$ equals $r_k^*(x)$ are included in $\Rset_k(q)$.
Unlike forward $k$NN search, $\Rset_k(q)$ has variable size and may be empty or contain far more than $k$ objects.
Because an object's $k$-NN radius never decreases with $k$, every answer at rank $k$ remains an answer for all larger ranks.
Approximate R$k$NN search aims to retrieve an answer set with high recall against $\Rset_k(q)$ while keeping query latency and index memory low.

\smallskip\noindent\textbf{Proximity Graphs and Relative-Neighborhood Pruning.}
Computing exact nearest neighbors by linear scan is too slow on large high-dimensional datasets.
Graph-based ANN indexes instead organize objects into a directed proximity graph $G=(X,E)$, where each vertex $x \in X$ maintains an out-neighborhood $N_G^+(x)$~\cite{wang2021}.
Queries are answered by best-first beam search from one or more entry vertices, using a candidate queue and a bounded result set of size $\mathit{ef}$.
At each step, the search pops the closest unexpanded vertex from the queue, evaluates its unvisited outgoing neighbors, and updates both sets.
Traversal stops once no remaining candidate can improve the bounded result set.

To keep the graph sparse yet navigable, indexes such as HNSW~\cite{malkov2020}, NSG~\cite{fu2019}, and Vamana~\cite{diskann2019} prune edges using relative-neighborhood rules formalized by MRNG~\cite{fu2019}.
For each vertex $x$, candidates are scanned in nondecreasing order of distance to $x$.
A candidate $y$ enters $N_G^+(x)$ unless an already selected neighbor $z \in N_G^+(x)$ satisfies $\norm{x-z} < \norm{x-y}$ and $\norm{z-y} < \norm{x-y}$.
Geometrically, this occlusion rule discards redundant neighbors in the same direction, spreading edges across diverse directions and longer scales.
Because exact MRNG construction takes $O(n^3)$ time, practical indexes apply this pruning rule to a local candidate pool under an out-degree cap.
In standard pipelines (e.g., HNSW, Vamana, and common NSG implementations), each vertex prunes its forward candidates first and adds reverse edges afterward to improve connectivity.

\smallskip\noindent\textbf{Power Distance and Euclidean Lifting.}
Standard beam search orders vertices by Euclidean distance $\norm{q-x}$, which does not align with R$k$NN membership because $r_k^*(x)$ varies across objects and with $k$.
A classical way to align the search score with the R$k$NN condition is the \emph{power distance}~\cite{aurenhammer1987}:
\begin{equation}\label{eq:power_dist}
s_k^*(q,x) = \norm{q-x}^2 - H_x^*(k),
\end{equation}
where $H_x^*(k) = r_k^*(x)^2$ is the squared $k$-NN radius of $x$.
Under Eq.~\eqref{eq:power_dist}, an object $x$ belongs to $\Rset_k(q)$ if and only if $s_k^*(q,x) \le 0$.
Every true answer therefore receives a non-positive score and ranks ahead of every non-answer, turning R$k$NN search into finding all vertices with $s_k^*(q,x) \le 0$.

For a fixed $k$, Euclidean lifting maps power distance to standard Euclidean distance in $\mathbb{R}^{d+1}$~\cite{aurenhammer1987,levy2015}.
Fix a lifting radius $R$ larger than every $K$-NN radius in $X$.
Each object $x \in X$ is lifted into $\mathbb{R}^{d+1}$ by appending $h_x(k) = \sqrt{R^2 - H_x^*(k)}$, while the query is placed on the base hyperplane as $q' = (q, 0)$.

\begin{lemma}[Power-Distance Equivalence~\cite{aurenhammer1987,levy2015}]\label{lem:power_lift}
Let $x^{(k)} = (x, h_x(k))$ and $q' = (q, 0)$ in $\mathbb{R}^{d+1}$.
For any $q \in \mathbb{R}^d$, $x \in X$, and $k \in \Kset$, we have $\norm{q' - x^{(k)}}^2 = R^2 + s_k^*(q,x)$.
Thus, $x \in \Rset_k(q)$ if and only if $\norm{q' - x^{(k)}} \le R$, and $s_k^*(q,x)$ induces the same ranking on $X$ as $\norm{q' - x^{(k)}}$.
\end{lemma}

\begin{figure}[t]
\centering
\includegraphics[width=\columnwidth]{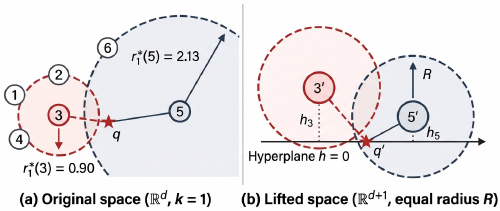}
\caption{Original-space vs.\ lifted power-distance geometry on $X=\{x_1,\dots,x_6\}$ ($q$, $k{=}1$).}\label{fig:lifting}
\Description{Two-panel diagram showing original space where x3 is closer than x5 yet only x5 covers q, versus lifted space where x5 is closer to q' than x3.}
\end{figure}

\begin{example}\label{ex:lift}
Fig.~\ref{fig:lifting} illustrates this geometry on six points at $k{=}1$, where $x_1$--$x_4$ form a dense cluster and $x_5$ lies far away with a large radius.
In the original space (Fig.~\ref{fig:lifting}(a)), $x_3$ lies closer to $q$ than $x_5$ but misses $q$ with its small ball.
By contrast, $x_5$ covers $q$ and receives a negative power distance.
After lifting with $R{=}2.4$ (Fig.~\ref{fig:lifting}(b)), all balls share radius $R$, making $x_5^{(1)}$ closer to $q'$ than $x_3^{(1)}$.
\end{example}

By Lemma~\ref{lem:power_lift}, one can index the lifted points $x^{(k)}$ with a standard proximity graph (e.g., Precinct\footnote{\url{https://docs.rs/crate/precinct/latest}}).
However, the lifted coordinates depend on both $k$ and $R$.
To support varying $k$, one straightforward approach is to build a separate graph for each rank, incurring prohibitive build time and memory overhead.
In Section~\ref{sec:decoupling}, we prove that one original-space graph suffices for power-distance navigation across all $k \in \Kset$.
\section{Power-Distance Navigation Graph}\label{sec:decoupling}

Instead of indexing $k$-specific lifted spaces, \PDG{} navigates a single original-space proximity graph directly by power distance for all $k \in \Kset$.
This section establishes the theoretical and structural foundation of \PDG{}.
In Section~\ref{sec:nav_theory}, we prove that all supported ranks share a common navigation geometry on one original-space graph, even under bounded radius errors.
In Section~\ref{sec:decoupling_exp}, we show why reaching vertices near the query is still insufficient for distant large-radius answers, and adjust standard proximity-graph construction to bridge this gap.

\subsection{Power-Distance Navigation Analysis}\label{sec:nav_theory}

Compared with squared Euclidean distance, the power distance $s_k^*(q,x) = \norm{q-x}^2 - H_x^*(k)$ subtracts a squared $k$-NN radius that varies irregularly across objects and with $k$.
This makes $s_k^*(q,x)$ non-convex and difficult to analyze directly in the original space.
To bypass this difficulty, we express $s_k^*(q,x)$ through a family of affine functions.
For each database object $p_i \in X$ and query $q$, define
\begin{equation}\label{eq:affine_fi}
f_i(q,x) = \norm{q-x}^2 - \norm{p_i-x}^2 = 2(p_i{-}q)^\top x + \norm{q}^2 - \norm{p_i}^2.
\end{equation}
Because the quadratic term $\norm{x}^2$ cancels out, each $f_i(q,\cdot)$ is affine in $x$.
Let $\tilde{s}_k(q,x)$ denote the $(k{+}1)$-th largest value in $\{f_i(q,x)\}_{i=1}^n$, and let $\delta_q = \min_{p_i \in X}\norm{q - p_i}$ be the distance from $q$ to its nearest database object.
The next theorem shows that $\tilde{s}_k(q,\cdot)$ decreases steadily along the segment toward $q$ for every rank $k$.

\begin{theorem}[Radial Decrease]\label{thm:contraction}
The continuous field $\tilde{s}_k(q,\cdot)$ satisfies:
\begin{enumerate}
    \item \emph{Exact vertex agreement:} For every $x \in X$ and $k \in \Kset$, $\tilde{s}_k(q,x) = s_k^*(q,x)$, and all ranks $k \in \Kset$ share the same affine family $\{f_i(q,\cdot)\}_{i=1}^n$.
    \item \emph{Steady radial decrease:} For any $x \in \mathbb{R}^d$, $t \in [0,1]$, and $x_t = (1-t)x + tq$,
    \begin{equation}\label{eq:contraction}
    \tilde{s}_k(q, x_t) \le (1-t)\,\tilde{s}_k(q, x) - t\,\delta_q^2.
    \end{equation}
\end{enumerate}
\end{theorem}

\begin{proof}
(1) For any $x \in X$, the self-distance $\norm{x-x}^2 = 0$ belongs to $\{\norm{p_i-x}^2\}_{i=1}^n$, so $H_x^*(k)$ is the $(k{+}1)$-th smallest squared distance in $X$.
Subtracting it from $\norm{q-x}^2$ reverses the order, making $s_k^*(q,x)$ the $(k{+}1)$-th largest value in $\{f_i(q,x)\}_{i=1}^n$.

(2) At $q$, every function satisfies $f_i(q,q) = -\norm{q-p_i}^2 \le -\delta_q^2$.
Since $f_i(q,\cdot)$ is affine, we have
\[
f_i(q, x_t) = (1-t)f_i(q,x) + t f_i(q,q) \le (1-t)f_i(q,x) - t\delta_q^2.
\]
Because $1-t \ge 0$, the right-hand side preserves the rank order.
Taking the $(k{+}1)$-th largest value on both sides proves Eq.~\eqref{eq:contraction}.
\end{proof}

Theorem~\ref{thm:contraction} explains why all ranks share a common navigation geometry in continuous space.
At $q$, every function $f_i(q,\cdot)$ is at most $-\delta_q^2$, so moving toward $q$ pulls the entire family downward at the same rate.
Its $(k{+}1)$-th largest value must therefore drop despite local radius fluctuations.
While prior work noted that R$k$NN influence zones are star-shaped~\cite{cheema2011}, Eq.~\eqref{eq:contraction} quantifies how fast the score drops toward $q$ across all ranks.

\begin{figure}[t]
\centering
\includegraphics[width=\columnwidth]{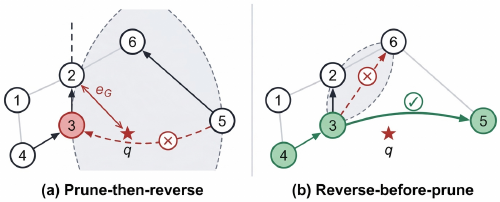}
\caption{Directional ray residual and graph construction on $X=\{x_1,\dots,x_6\}$ (candidate size $M{=}3$, $k{=}1$).}\label{fig:nav_res}
\Description{Two-panel graph diagram comparing prune-then-reverse, where edge 5 to 3 is pruned by 6 inside the occlusion lune and search stalls at 3 with ray residual e_G, against reverse-before-prune, where escape edge 3 to 5 is retained and search reaches 5.}
\end{figure}

On a discrete proximity graph, however, outgoing edges rarely point directly at $q$.
To bound where greedy traversal can stall on a directed graph $G = (X,E)$, we define the \emph{directional ray residual} of a vertex $x$:
\begin{equation}\label{eq:ray_residual}
e_G(q,x) = \min_{z \in N_G^+(x)} \inf_{\lambda \ge 1} \norm{q - x - \lambda(z - x)},
\end{equation}
setting $e_G(q,x) = +\infty$ when $N_G^+(x) = \emptyset$.
Geometrically, each neighbor $z$ defines a forward ray starting at $z$ along $z - x$, and $e_G(q,x)$ is the shortest distance from $q$ to these rays (Fig.~\ref{fig:nav_res}(a)).
Applying the same affine representation along these rays bounds any local minimum of $s_k^*(q,\cdot)$ on $G$ by this $k$-invariant quantity.

\begin{theorem}[Navigation Residual Bound]\label{thm:residual}
Let $G = (X,E)$ be a directed graph with $N_G^+(x) \neq \emptyset$.
Fix any $k \in \Kset$.
If $s_k^*(q,z) \ge s_k^*(q,x)$ for all $z \in N_G^+(x)$, then $s_k^*(q,x) \le e_G(q,x)^2$.
\end{theorem}

\begin{proof}
Fix any $z \in N_G^+(x)$ and $\lambda \ge 1$, and set $w = x + \lambda(z - x)$ so that $z = (1 - \frac{1}{\lambda})x + \frac{1}{\lambda}w$.
Since $f_i(q,w) = \norm{q-w}^2 - \norm{p_i-w}^2 \le \norm{q-w}^2$ and $f_i(q,\cdot)$ is affine, we obtain
\[
f_i(q,z) \le \Bigl(1-\frac{1}{\lambda}\Bigr)f_i(q,x) + \frac{1}{\lambda}\norm{q-w}^2.
\]
As $1 - \frac{1}{\lambda} \ge 0$, taking the $(k{+}1)$-th largest value on both sides yields
\[
s_k^*(q,z) \le \Bigl(1-\frac{1}{\lambda}\Bigr)s_k^*(q,x) + \frac{1}{\lambda}\norm{q-w}^2.
\]
Because $x$ is a local minimum, $s_k^*(q,x) \le s_k^*(q,z)$.
Rearranging terms and multiplying by $\lambda$ gives $s_k^*(q,x) \le \norm{q-w}^2$.
Taking the infimum over $\lambda \ge 1$ and the minimum over $z \in N_G^+(x)$ completes the proof.
\end{proof}

Theorem~\ref{thm:residual} explains why a single original-space graph supports all query ranks.
Whenever $x$ has an outgoing edge pointing near $q$, $e_G(q,x)$ is small, preventing greedy search from stalling at a large power distance.
Because $e_G(q,x)$ depends only on original-space edges, this bound holds uniformly for all $k \in \Kset$.
In Fig.~\ref{fig:nav_res}(a), even though the outgoing edges of $x_3$ point away from $q$, its local-minimum score remains bounded by $e_G(q,x_3)^2$.
Next, we translate this score bound into Euclidean distance.

\begin{corollary}[Local-Minimum Distance Bound]\label{cor:shell}
Fix any $k \in \Kset$.
Let $x \in X$ be a local minimum of $s_k^*(q,\cdot)$ on $G$ with $s_k^*(q,x) > 0$, and set $d_q = \norm{q-x}$.
Suppose some $z \in N_G^+(x)$ has length $l = \norm{z-x} > 0$ and angle $\theta \in [0, \pi/2)$ to $q - x$ with $d_q \cos\theta \ge l$.
Then $r_k^*(x) < d_q \le r_k^*(x)/\cos\theta$.
\end{corollary}

\begin{proof}
Set $\lambda = (d_q \cos\theta)/l \ge 1$.
This projects $q$ orthogonally onto the ray $x + \lambda(z - x)$, giving $e_G(q,x)^2 \le d_q^2 \sin^2\theta$.
By Theorem~\ref{thm:residual}, $0 < d_q^2 - r_k^*(x)^2 = s_k^*(q,x) \le d_q^2 \sin^2\theta$, so $d_q^2 \cos^2\theta \le r_k^*(x)^2$, completing the proof.
\end{proof}

For example, if an outgoing edge lies within $30^\circ$ of $q - x$ with $d_q \cos\theta \ge l$, any positive local minimum stays within $1.155\,r_k^*(x)$ of $q$ regardless of $k$.
This connects directly to relative-neighborhood pruning in Section~\ref{sec:bg}: by spreading edges across diverse directions and scales, an MRNG-pruned graph keeps $\theta$ small across all ranks.

The results above assume exact squared radii $H_v^*(k)$.
In practice, stored radii are approximate due to estimation, compression, or dynamic updates.
Let $\widehat{H}_v(k)$ denote the approximate squared radius of vertex $v$, with approximate power distance $\widehat{s}_k(q,v) = \norm{q-v}^2 - \widehat{H}_v(k)$.
The next corollary extends Theorem~\ref{thm:residual} to bounded radius errors.

\begin{corollary}[Bounded-Error Navigation Residual]\label{cor:err_residual}
Fix any $k \in \Kset$.
Suppose $|\widehat{H}_v(k) - H_v^*(k)| \le \epsilon_v$ for every $v \in X$.
If $x \in X$ with $N_G^+(x) \neq \emptyset$ is a local minimum of $\widehat{s}_k(q,\cdot)$ on $G$, then
\begin{equation}\label{eq:err_residual}
s_k^*(q,x) \le \min_{z \in N_G^+(x)} \inf_{\lambda \ge 1} \Bigl(\norm{q - x - \lambda(z - x)}^2 + \lambda(\epsilon_x + \epsilon_z)\Bigr).
\end{equation}
\end{corollary}

\begin{proof}
Since $x$ is a local minimum of $\widehat{s}_k$ and $|\widehat{s}_k(q,v) - s_k^*(q,v)| \le \epsilon_v$, we have $s_k^*(q,x) \le s_k^*(q,z) + \epsilon_x + \epsilon_z$.
Substituting the upper bound on $s_k^*(q,z)$ from Theorem~\ref{thm:residual}'s proof, subtracting $(1 - \frac{1}{\lambda})s_k^*(q,x)$, and multiplying by $\lambda \ge 1$ proves Eq.~\eqref{eq:err_residual}.
\end{proof}

Corollary~\ref{cor:err_residual} shows that when outgoing edges reach toward $q$ with modest $\lambda$, small radius errors perturb the navigation bound only slightly.
Approximate or compressed radii can therefore guide traversal much like exact radii.

\subsection{Graph Construction}\label{sec:decoupling_exp}

Section~\ref{sec:nav_theory} shows that a single original-space graph can guide power-distance search into the neighborhood of $q$.
For R$k$NN, however, reaching vertices near $q$ is not enough, because a true answer $y$ with a large $k$-NN radius may lie far from $q$.
A dense-cluster vertex $u$ near $q$ rarely lists such a distant object $y$ among its own nearest neighbors.
Writing $\NN_m(y;X)$ for the $m$ nearest neighbors of $y$ in $X\setminus\{y\}$, the next proposition shows that the reverse relation holds in exact $K$-NN lists.

\begin{proposition}[Reverse $K$-NN Inclusion]\label{prop:escape}
Let $y\in\Rset_k(q)$ with $k\ge 2$, and let $u\in X\setminus\{y\}$ satisfy $\norm{q-u} < r_k^*(y) - \norm{q-y}$.
Then $u \in \NN_{k-1}(y;X) \subseteq \NN_K(y;X)$.
\end{proposition}

\begin{proof}
By the triangle inequality, $\norm{y-u} \le \norm{y-q} + \norm{q-u} < r_k^*(y)$.
Thus $u$ is closer to $y$ than $y$'s $k$-th nearest neighbor in $X\setminus\{y\}$, giving $u\in\NN_{k-1}(y;X)\subseteq\NN_K(y;X)$.
\end{proof}

Because $\Rset_1(q) \subseteq \Rset_K(q)$, applying Proposition~\ref{prop:escape} at rank $K \ge 2$ also covers $k{=}1$ queries: any nearby vertex $u$ with $\norm{q-u} < r_K^*(y) - \norm{q-y}$ still lies in $\NN_K(y;X)$.
Proposition~\ref{prop:escape} thus reveals a clear structural asymmetry: while $u$ rarely includes the distant answer $y$, $y$'s own $K$-NN list already contains $u$.
Retaining the escape edge $u\to y$ therefore depends on when reverse candidates enter graph construction.

\begin{algorithm}[t]
\small
\setcounter{AlgoLine}{0}
\LinesNumbered
\caption{\PDG{} Index Construction}\label{alg:build}
\KwIn{Dataset $X$, max rank $K$, candidate size $M \ge K$, max out-degree $\Delta_{\max}$}
\KwOut{Single graph $G=(X,E)$, \BMRC{} records, entry set $\mathcal{E}$}

\SetKwFunction{EncodeBMRC}{EncodeBMRC}
\SetKwFunction{MRNGPrune}{MRNGPrune}

Compute approximate $M$-NN lists $C^+(x)$ for all $x \in X$ via NN-Descent\;
\ForEach{$x \in X$}{
    Extract squared radii $H_x^{\mathrm{idx}}(1..K)$ from top-$K$ of $C^+(x)$\;
    $\mathrm{BMRC}(x) \leftarrow$ \EncodeBMRC{$H_x^{\mathrm{idx}}$}\;
}
Initialize $C^-(u) \leftarrow \emptyset$ for all $u \in X$\;
\ForEach{$x \in X$ \textbf{and} $u \in C^+(x)$}{
    $C^-(u) \leftarrow C^-(u) \cup \{x\}$\;
}
\ForEach{$u \in X$}{
    $N_G^+(u) \leftarrow$ \MRNGPrune{$u,\, C^+(u)\cup C^-(u),\, \Delta_{\max}$}\;
}
Ensure connectivity of $G$, select entry set $\mathcal{E}$, and clear tombstones\;
\Return $(G, \mathrm{BMRC}, \mathcal{E})$\;
\end{algorithm}

\smallskip\noindent\textbf{Reversing the Pruning Order.}
We construct a single original-space proximity graph shared across all $k\in\Kset$ using MRNG pruning.
As noted in Section~\ref{sec:bg}, standard pipelines (e.g., HNSW, Vamana, and common NSG implementations) follow a \emph{prune-then-reverse} order: each vertex prunes its forward candidates first, and only the surviving edges are reversed.
This order breaks down for a distant answer $y$ with a large radius.
During forward pruning at $y$, closer cluster or bridge points often occlude the edge to a nearby vertex $u$.
Once $y\to u$ is pruned, the reverse link $u\to y$ is never added.

\PDG{} instead uses a \emph{reverse-before-prune} order.
Before MRNG pruning, we transpose all initial neighbor lists and merge each vertex's reverse candidates with its forward candidates.
At a nearby vertex $u$, a distant reverse candidate $y$ survives pruning as long as no closer selected neighbor lies in the occlusion region toward $y$---a condition readily met on cluster boundaries and along uncovered directions.
The escape edge $u\to y$ can therefore survive under the same out-degree cap $\Delta_{\max}$, without adding $k$-specific edges or extra per-edge metadata.

\begin{example}\label{ex:rbp}
Fig.~\ref{fig:nav_res} compares both orders on the six-point dataset.
Vertex $x_3$'s initial candidates all lie inside the dense cluster, while $x_5$'s candidate list includes $x_3$ (consistent with Proposition~\ref{prop:escape}).
Under prune-then-reverse (Fig.~\ref{fig:nav_res}(a)), $x_6$ occludes the edge from $x_5$ to $x_3$.
Because no reverse link is created, greedy search from $x_4$ stalls at $x_3$.
Under reverse-before-prune (Fig.~\ref{fig:nav_res}(b)), $x_5$ enters $x_3$'s candidate pool before pruning.
At $x_3$, $x_2$ prunes the edge to $x_6$ but does not occlude $x_5$.
Search then follows $x_4{\to}x_3{\to}x_5$ to answer $k{=}1$, and retrieves all answers at $k{=}2$ on the same graph.
\end{example}

\smallskip\noindent\textbf{Offline Index Construction.}
Algorithm~\ref{alg:build} outlines the offline build procedure.
It first runs NN-Descent to compute approximate $M$-NN lists $C^+(x)$ with $M \ge K$ (line~1).
These lists are reused for two steps: extracting each vertex's estimated squared radii $H_x^{\mathrm{idx}}(1..K)$ for \BMRC{} encoding (lines~2--4), and transposing $C^+$ into reverse candidate lists $C^-$ before MRNG pruning under out-degree cap $\Delta_{\max}$ (lines~5--9).
Finally, Algorithm~\ref{alg:build} ensures graph connectivity, selects the search entry set $\mathcal{E}$, and marks all vertices as active for subsequent updates (line~10).
Once a single graph $G$ serves all $k\in\Kset$, storing the squared-radius table becomes the main memory bottleneck, which we address through radius compression in Section~\ref{sec:bmrc}.

\section{Bounded Monotonic Radius Compression}\label{sec:bmrc}

Once a single graph serves all $k \in \Kset$, storing the uncompressed squared-radius table $H^{\mathrm{idx}}$ requires $O(nK)$ words and becomes the dominant auxiliary space cost.
Here, each entry $H_x^{\mathrm{idx}}(k)$ stores the estimated squared $k$-NN radius of object $x$ extracted during graph construction.
Two properties allow us to compress this table with minimal impact on search quality.
First, each object's squared radii $H_x^{\mathrm{idx}}(1) \le \cdots \le H_x^{\mathrm{idx}}(K)$ form a nondecreasing sequence.
Second, most candidates visited during traversal lie far from the decision boundary $\norm{q-x}^2 = H_x^{\mathrm{idx}}(k)$, and Corollary~\ref{cor:err_residual} shows that power-distance navigation tolerates small bounded radius errors.
Storing every entry in full precision is therefore unnecessary.
In this section, we present \emph{Bounded Monotonic Radius Compression} (\BMRC{}), which compresses each radius sequence with deterministic error bounds and $O(1)$ decoding.

\subsection{The Encoding and Decoding Methods}\label{sec:bmrc_enc}

\begin{figure}[t]
\centering
\includegraphics[width=\columnwidth]{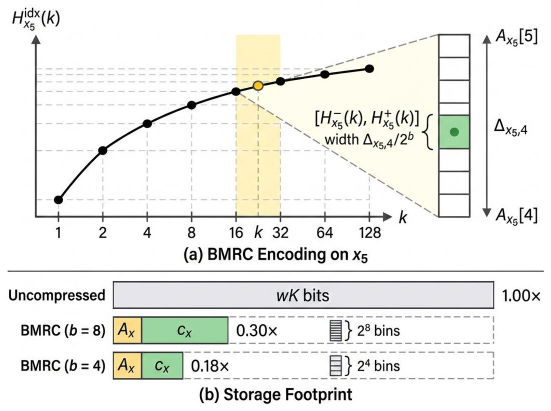}
\caption{Illustration of \BMRC{} encoding and storage footprint on $x_5$ ($K{=}128$, $m{=}8$, $w{=}32$).}\label{fig:bmrc}
\Description{Two-panel diagram showing (a) the monotonic squared-radius curve of object x5 partitioned by log-spaced segment endpoints with an expanded uniform subinterval scale for segment [16, 32], and (b) proportional storage bars comparing uncompressed radii against BMRC at b=8 and b=4 together with their subinterval resolutions.}
\end{figure}

\BMRC{} encodes each object's sequence $H_x^{\mathrm{idx}}$ independently into a fixed-size record, enabling $O(1)$ random-access decoding during search while confining dynamic updates to affected objects.

\smallskip\noindent\textbf{Encoding.}
In high-dimensional spaces, $k$-NN radii typically grow steeply at small $k$ and flatten at larger $k$.
To match this shape, \BMRC{} selects $m$ log-spaced segment endpoints $1 = k_0 < k_1 < \cdots < k_{m-1} = K$ and stores their exact values $A_x[j] = H_x^{\mathrm{idx}}(k_j)$.
These endpoints divide $\Kset$ into $m{-}1$ segments $I_j = [k_j, k_{j+1}]$, each with span $\Delta_{x,j} = A_x[j{+}1] - A_x[j] \ge 0$.
For any interior rank $k \in (k_j, k_{j+1})$, we normalize its relative position within $I_j$ as
$p_x(k) = (H_x^{\mathrm{idx}}(k) - A_x[j]) / \Delta_{x,j} \in [0, 1]$,
setting $p_x(k) = 0$ when $\Delta_{x,j} = 0$.
We then encode $p_x(k)$ as a $b$-bit code over $L = 2^b$ uniform subintervals:
\begin{equation}\label{eq:bmrc_enc}
c_x(k) = \min\bigl(L - 1,\, \lfloor L \cdot p_x(k) \rfloor\bigr) \in \{0, \dots, L-1\}.
\end{equation}
Let $w$ denote the bit width of an exact scalar value.
Excluding a small shared $O(K)$-entry lookup table, each object's record occupies
\begin{equation}\label{eq:bmrc_space}
S_{\mathrm{BMRC}} = w m + b(K - m)\ \text{bits}.
\end{equation}


\smallskip\noindent\textbf{Decoding.}
At query time, the shared lookup table maps any rank $k \in \Kset$ to its segment index $j$ and code offset in $O(1)$ time.
If $k = k_j$, decoding returns the exact endpoint $H_x^-(k) = H_x^+(k) = \widehat{H}_x(k) = A_x[j]$.
Otherwise, it reads $c = c_x(k)$ and computes the two-sided interval and midpoint in $O(1)$ time:
\begin{equation}\label{eq:bmrc_dec}
\begin{aligned}
H_x^-(k) &= A_x[j] + \frac{c}{L}\Delta_{x,j}, \qquad
H_x^+(k) = A_x[j] + \frac{c+1}{L}\Delta_{x,j}, \\
\widehat{H}_x(k) &= \frac{1}{2}\bigl(H_x^-(k) + H_x^+(k)\bigr).
\end{aligned}
\end{equation}

\begin{example}\label{ex:bmrc}
Fig.~\ref{fig:bmrc}(a) illustrates \BMRC{} on an object $x_5$ for $K{=}128$, dividing its squared-radius sequence with $m{=}8$ log-spaced endpoints $\{1, 2, 4, 8, 16, 32, 64, 128\}$.
Given any interior rank $k \in (16, 32)$, the lookup table maps $k$ to segment $I_4 = [16, 32]$ in $O(1)$ time, reads $c_{x_5}(k)$, and reconstructs the interval $[H_{x_5}^-(k), H_{x_5}^+(k)]$ of width $\Delta_{x_5,4}/2^b$.
Fig.~\ref{fig:bmrc}(b) further illustrates how the bit width $b$ trades storage size against interval width.
\end{example}

\subsection{Error Bounds and Complexity Analysis}\label{sec:bmrc_theory}

The next theorem establishes the containment, interval-width, and monotonicity properties of \BMRC{}.

\begin{theorem}[Two-Sided Bounds on Encoded Inputs]\label{thm:bmrc}
For any nondecreasing sequence $H_x^{\mathrm{idx}}(1) \le \cdots \le H_x^{\mathrm{idx}}(K)$ encoded and decoded by Eqs.~\eqref{eq:bmrc_enc} and~\eqref{eq:bmrc_dec}:
\begin{enumerate}
    \item \emph{Containment:} $H_x^-(k) \le H_x^{\mathrm{idx}}(k) \le H_x^+(k)$ for every $k \in \Kset$.
    \item \emph{Interval width:} If $k = k_j$ or $\Delta_{x,j} = 0$, then $H_x^+(k) - H_x^-(k) = 0$. Otherwise, $H_x^+(k) - H_x^-(k) = \Delta_{x,j}/2^b$ and $|\widehat{H}_x(k) - H_x^{\mathrm{idx}}(k)| \le \Delta_{x,j}/2^{b+1}$.
    \item \emph{Monotonicity:} For any $k < k'$ in $\Kset$, $H_x^-(k) \le H_x^-(k')$ and $H_x^+(k) \le H_x^+(k')$.
\end{enumerate}
\end{theorem}

\begin{proof}
If $k = k_j$ or $\Delta_{x,j} = 0$, decoding returns $A_x[j] = H_x^{\mathrm{idx}}(k)$ with zero interval width.
For an interior rank $k \in (k_j, k_{j+1})$ with $\Delta_{x,j} > 0$, Eq.~\eqref{eq:bmrc_enc} implies $c/L \le p_x(k) \le (c+1)/L$; scaling by $\Delta_{x,j}$ and adding $A_x[j]$ yields (1) and (2).
For (3), within each segment $I_j$, both endpoints and interior codes satisfy $A_x[j] \le H_x^-(k) \le H_x^+(k) \le A_x[j{+}1]$, and $c_x(k)$ is nondecreasing in $k$ because $p_x(k)$ and $\min(L{-}1, \lfloor L\cdot \rfloor)$ are nondecreasing.
Since the stored endpoints $A_x[0] \le \cdots \le A_x[m{-}1]$ are also nondecreasing, both $H_x^-(k)$ and $H_x^+(k)$ are nondecreasing across all $k \in \Kset$.
\end{proof}

Theorem~\ref{thm:bmrc} connects directly to our navigation analysis in Section~\ref{sec:nav_theory}: by the triangle inequality, combining the midpoint error $\Delta_{v,j}/2^{b+1}$ with the offline radius estimation error $|H_v^{\mathrm{idx}}(k) - H_v^*(k)|$ determines the error bound $\epsilon_v$ in Corollary~\ref{cor:err_residual}.
In addition, the interval $[H_x^-(k), H_x^+(k)]$ supports direct membership checks relative to $H_x^{\mathrm{idx}}(k)$: an object $x$ is safely accepted whenever $\norm{q-x}^2 \le H_x^-(k)$ and safely rejected whenever $\norm{q-x}^2 > H_x^+(k)$, leaving only candidates with $H_x^-(k) < \norm{q-x}^2 \le H_x^+(k)$ ambiguous.

\smallskip\noindent\textbf{Complexity Analysis.}
Offline encoding scans each object's radius sequence once in $O(nK)$ total time ($O(K)$ per object), while online decoding runs in $O(1)$ time per vertex access.
For a fixed scalar width $w$ and $m = O(\log K)$ log-spaced endpoints, Eq.~\eqref{eq:bmrc_space} requires $O(nbK)$ bits of storage across the dataset, plus a shared $O(K)$-entry lookup table.
Compared with the uncompressed $wK$ bits per object, the compression ratio approaches $w/b$ whenever $wm \ll bK$.
The bit width $b$ directly governs the trade-off between space and interval width: increasing $b$ shrinks the interval width $\Delta_{x,j}/2^b$ exponentially while per-object storage grows only linearly in $b$.
For instance, $b{=}8$ (\BMRC{}-8bit) divides each segment into $256$ subintervals to yield tight bounds, whereas $b{=}4$ (\BMRC{}-4bit) further lowers space at the cost of wider intervals.
We next describe how PDG uses these decoded bounds for online search and dynamic updates in Section ~\ref{sec:search}.
\section{Online Index Operations}\label{sec:search}

Using the single original-space graph $G$ and per-object \BMRC{} records, \PDG{} answers arbitrary-$k$ queries with a single power-distance traversal.
Because \PDG{} stores no explicit reverse lists and keeps each object's radius sequence in an independent fixed-size record, the same search procedure also supports dynamic updates.
Locating the objects affected by an insertion or deletion reduces to an internal query at $k{=}K$, followed by local \BMRC{} updates.

\subsection{Power-Distance Navigation Search}\label{sec:query_exec}

Given a query $(q,k)$ and beam width $\mathit{ef}$, \PDG{} runs a single best-first traversal on $G=(X,E)$ ordered by decoded power scores $\widehat{s}_k(q,v) = \norm{q-v}^2 - \widehat{H}_v(k)$.
During traversal, each query maintains a max-heap $B$ of capacity $\mathit{ef}$ holding the lowest scores seen so far, a min-heap $Q$ of unexpanded vertices, a visited set $V$, an enqueued set $I_Q$, and an unbounded answer set $Y$.
Algorithm~\ref{alg:search} details the search procedure.

\begin{algorithm}[t]
\small
\setcounter{AlgoLine}{0}
\LinesNumbered
\caption{Power-Distance Navigation Search}\label{alg:search}
\KwIn{Graph $G=(X,E)$, \BMRC{} records, entry set $\mathcal{E}$, query $(q,k)$, beam width $\mathit{ef}$, excluded object $\mathrm{excl}$ ($\bot$ for external queries)}
\KwOut{Approximate reverse $k$-NN set $Y$}

\SetKwFunction{PDGSearch}{PDGSearch}
\SetKwFunction{Evaluate}{Evaluate}
\SetKwFunction{DecodeBMRC}{DecodeBMRC}

\Proc{\PDGSearch{$G, \mathrm{BMRC}, \mathcal{E}, q, k, \mathit{ef}, \mathrm{excl}$}}{
    $Y, B, Q, V, I_Q \leftarrow \emptyset$\;
    \ForEach{$v_0 \in \mathcal{E}$}{
        \Evaluate{$v_0$}\;
    }
    \While{$Q \neq \emptyset$}{
        $(s_u, u) \leftarrow Q.\textnormal{popMin}()$\;
        \If{$s_u > 0$ \textbf{and} $|B| = \mathit{ef}$ \textbf{and} $s_u > \max(B)$}{
            \textbf{break}\;
        }
        \ForEach{$y \in N_G^+(u) \setminus V$}{
            \Evaluate{$y$}\;
        }
    }
    \Return $Y$\;
}
\Proc{\Evaluate{$v$}}{
    $V \leftarrow V \cup \{v\}$\;
    $\widehat{H} \leftarrow$ \DecodeBMRC{$v, k$}\;
    $s \leftarrow \norm{q - v}^2 - \widehat{H}$\;
    \If{$v$ \textnormal{is active} \textbf{and} $v \neq \mathrm{excl}$ \textbf{and} $s \le 0$}{
        $Y \leftarrow Y \cup \{v\}$\;
        $Q.\textnormal{push}(s, v)$\;
        $I_Q \leftarrow I_Q \cup \{v\}$\;
    }
    \If{$|B| < \mathit{ef}$ \textbf{or} $s < \max(B)$}{
        $B.\textnormal{insert}(s, v)$\;
        \If{$|B| > \mathit{ef}$}{
            $B.\textnormal{evictMax}()$\;
        }
        \If{$v \notin I_Q$}{
            $Q.\textnormal{push}(s, v)$\;
            $I_Q \leftarrow I_Q \cup \{v\}$\;
        }
    }
}
\end{algorithm}

\smallskip\noindent\textbf{Search Procedure.}
Algorithm~\ref{alg:search} sets $\mathrm{excl}=\bot$ for external queries and $\mathrm{excl}=p$ for internal update queries.
It first evaluates all entry vertices in $\mathcal{E}$ (lines~2--4) and then repeatedly expands the vertex $u$ with the smallest score $s_u$ in $Q$ (lines~5--10).
Inside $\text{Evaluate}(v)$ (lines~12--26), \BMRC{} decodes the midpoint $\widehat{H}_v(k)$ in $O(1)$ time and computes $s = \norm{q-v}^2 - \widehat{H}_v(k)$.
Every active (not deleted) vertex $v \neq \mathrm{excl}$ with $s \le 0$ is added to $Y$.
By Theorem~\ref{thm:bmrc}, this midpoint check agrees with the uncompressed radius $H_v^{\mathrm{idx}}(k)$ for every vertex outside the narrow interval $(H_v^-(k), H_v^+(k)]$; under narrower bit widths such as \textsc{BMRC-4bit}, the decoded interval can optionally trigger exact verification only for candidates inside this interval.

Because an R$k$NN query can return more than $\mathit{ef}$ objects, every accepted answer is pushed into $Q$ regardless of $\mathit{ef}$ (lines~16--19), following unbounded range expansion~\cite{DBLP:journals/corr/abs-2502-13245}.
Since every accepted answer satisfies $s \le 0$, it is guaranteed to be expanded before the stopping condition in line~7 ($s_u > 0$) triggers.
Every evaluated vertex also updates the beam $B$ if it improves the top-$\mathit{ef}$ scores (lines~20--23), and enters $Q$ if it has not already been enqueued as an answer (lines~24--26).
This allows non-answer and deleted vertices to guide traversal without entering $Y$, while $I_Q$ prevents duplicates in $Q$.

\smallskip\noindent\textbf{Time Complexity.}
Let $P_q$ be the set of expanded vertices, $E_q = \sum_{u\in P_q}|N_G^+(u)|$ the number of scanned edges, and $V_q \le E_q + |\mathcal{E}|$ the number of distinct evaluated vertices.
With $O(1)$ lookups in $V$ and $I_Q$, each evaluated vertex performs one $O(d)$ squared Euclidean distance computation and one $O(1)$ \BMRC{} decode.
Because $I_Q$ ensures each evaluated vertex enters $Q$ at most once, $Q$ holds at most $V_q$ entries, $|B| \le \min(\mathit{ef}, V_q)$, and $|Y| \le V_q$.
Binary-heap execution therefore takes $O\bigl(E_q + V_q(d + \log V_q)\bigr)$ time per query, which is dominated by $O(d V_q)$ distance computations in high dimensions where $d \gg \log V_q$.

\subsection{Dynamic Updates}\label{sec:dynamic}

Inserting a new vector $p$ into $X$ can shrink $r_k^*$ ($k\in\Kset$) only for objects whose $K$-NN balls already cover $p$, namely those in $\Rset_K(p)$ before insertion~\cite{korn2000,DBLP:conf/sisap/FigueroaP09}.
Symmetrically, deleting $p\in X$ can expand $r_k^*$ only for objects in $\Rset_K^{\mathrm{int}}(p) = \Rset_K(p) \setminus \{p\}$ before deletion.
Existing hybrid indexes such as HRNN~\cite{xia2026} store explicit reverse lists alongside a ranked $k$NN graph; as a result, they process insertions and lazy deletions in separate phases, rebuild reverse lists upon deletion, and leave incomplete neighbor lists rather than supporting arbitrary interleaved updates.

Because \PDG{} stores no explicit reverse lists and encodes each object's radius sequence in an independent fixed-size \BMRC{} record, it supports insertions and deletions in any order by reusing Algorithm~\ref{alg:search}.
Rather than maintaining global $K$-NN lists, \PDG{} finds affected objects via an internal $\text{PDGSearch}$ call at $k{=}K$ with beam width $\mathit{ef}_{\mathrm{upd}}$ while excluding $p$ itself ($\mathrm{excl}{=}p$), and then updates their \BMRC{} records locally.
Algorithm~\ref{alg:dynamic} details both procedures.

\begin{algorithm}[t]
\small
\setcounter{AlgoLine}{0}
\LinesNumbered
\caption{Dynamic Index Updates on \PDG{}}\label{alg:dynamic}
\KwIn{Graph $G=(X,E)$, \BMRC{} records, entry set $\mathcal{E}$, target object $p$, update beam width $\mathit{ef}_{\mathrm{upd}}$, maximum out-degree $\Delta_{\max}$}
\KwOut{Updated graph $G$ and \BMRC{} records}

\SetKwFunction{Insert}{Insert}
\SetKwFunction{Delete}{Delete}
\SetKwFunction{ForwardKNN}{ForwardKNN}
\SetKwFunction{EncodeBMRC}{EncodeBMRC}
\SetKwFunction{MRNGPrune}{MRNGPrune}
\SetKwFunction{PDGSearch}{PDGSearch}
\SetKwFunction{DecodeAll}{DecodeAll}
\SetKwFunction{LocalKNN}{LocalKNN}

\Proc{\Insert{$p$}}{
    $(C_p, H_p^{\mathrm{idx}}) \leftarrow$ \ForwardKNN{$G, p, K, \mathit{ef}_{\mathrm{upd}}$}\;
    $\mathrm{BMRC}(p) \leftarrow$ \EncodeBMRC{$H_p^{\mathrm{idx}}$}\;
    $X \leftarrow X \cup \{p\}$\;
    $N_G^+(p) \leftarrow$ \MRNGPrune{$p, C_p, \Delta_{\max}$}\;
    \ForEach{$u \in N_G^+(p)$}{
        $N_G^+(u) \leftarrow$ \MRNGPrune{$u, N_G^+(u) \cup \{p\}, \Delta_{\max}$}\;
    }
    $\mathcal{A} \leftarrow$ \PDGSearch{$G, \mathrm{BMRC}, \mathcal{E}, p, K, \mathit{ef}_{\mathrm{upd}}, p$}\;
    \ForEach{\textnormal{active} $x \in \mathcal{A}$}{
        $\widehat{H}_x \leftarrow$ \DecodeAll{$x$}\;
        Insert $\norm{p - x}^2$ into $\widehat{H}_x$ in sorted order and drop rank $K{+}1$\;
        $\mathrm{BMRC}(x) \leftarrow$ \EncodeBMRC{$\widehat{H}_x$}\;
    }
}
\Proc{\Delete{$p$}}{
    $\mathcal{A} \leftarrow$ \PDGSearch{$G, \mathrm{BMRC}, \mathcal{E}, p, K, \mathit{ef}_{\mathrm{upd}}, p$}\;
    Mark $p$ as deleted\;
    \ForEach{\textnormal{active} $x \in \mathcal{A}$}{
        $H_x^{\mathrm{idx}} \leftarrow$ \LocalKNN{$G \setminus \{x\}, N_G^+(x), x, K$}\;
        $\mathrm{BMRC}(x) \leftarrow$ \EncodeBMRC{$H_x^{\mathrm{idx}}$}\;
    }
}
\end{algorithm}

\smallskip\noindent\textbf{Insertion.}
To insert a new object $p$, $\text{Insert}(p)$ first runs a forward $K$-NN search over active vertices of $G$ to obtain candidates $C_p$ and squared radii $H_p^{\mathrm{idx}}(1..K)$, encodes $\BMRC{}(p)$, and links $p$ bidirectionally into $G$ via MRNG pruning with out-degree capped at $\Delta_{\max}$ (lines~2--7).
It then calls $\text{PDGSearch}$ at $k{=}K$ with $\mathrm{excl}{=}p$ to find the affected set $\mathcal{A}\approx\Rset_K(p)$ (line~8).
Because insertion can only shrink existing radii, each active $x\in\mathcal{A}$ simply decodes $\widehat{H}_x(1..K)$, inserts $\norm{p-x}^2$ in sorted order while dropping rank $K{+}1$, and re-encodes $\BMRC{}(x)$ in place without extra graph searches (lines~9--12).

\smallskip\noindent\textbf{Deletion.}
To delete an existing object $p$, $\text{Delete}(p)$ first calls $\text{PDGSearch}$ at $k{=}K$ to identify $\mathcal{A}\approx\Rset_K^{\mathrm{int}}(p)$ (line~14).
It then marks $p$ as deleted using a 1-bit flag (line~15), excluding $p$ from query outputs and radius updates while keeping its edges intact for traversal so graph connectivity is preserved.
Unlike insertion, deletion can expand a neighbor's $K$-NN radius to a previously unstored $(K{+}1)$-th neighbor.
Each active $x\in\mathcal{A}$ therefore runs a local forward $K$-NN search starting from $N_G^+(x)$ over active vertices in $G\setminus\{x\}$ to refresh $H_x^{\mathrm{idx}}(1..K)$ and re-encode $\BMRC{}(x)$ (lines~16--18), clearing any error accumulated from prior insertions.
Rebuilding or compacting the graph to remove deleted vertices can be deferred until the fraction of deleted objects exceeds a threshold.

\smallskip\noindent\textbf{Update Cost.}
For any fixed dataset $X$ of size $n$ with distinct pairwise distances, each object has $K$ nearest neighbors, so double counting yields $\sum_{p\in X}|\Rset_K^{\mathrm{int}}(p)| = nK$.
Thus, deleting a uniformly random object affects $\mathbb{E}[|\Rset_K^{\mathrm{int}}(p)|]=K$ objects on average for any data distribution.
Similarly, if a new point $p$ and the $n$ points in $X$ are drawn i.i.d.\ from the same continuous distribution, applying the same identity to $X\cup\{p\}$ gives $\mathbb{E}[|\Rset_K(p)|]=K$ by symmetry.
Consequently, both operations touch $K$ objects in expectation: each insertion performs $K$ expected in-place record updates with no extra graph searches, whereas each deletion performs $K$ expected local forward searches.
\section{Experiments}\label{sec:exp}

\subsection{Experimental Setup}\label{sec:setup}

\noindent\textbf{Datasets.}
We evaluate \PDG{} on seven real-world datasets summarized in Table~\ref{tab:datasets}.
Six benchmarks are used for the main evaluations: \textbf{SIFT1M}~\cite{lowe2004} and \textbf{GIST1M}~\cite{oliva2001} from TexMex, \textbf{WIT1M}~\cite{wit2021} and \textbf{YouTube Audio}~\cite{youtube2016} following~\cite{zou2026}, and \textbf{BookCorpus} and \textbf{arXiv} following~\cite{xia2026}.
For scalability tests, we use five nested prefixes ($2\text{M}$--$10\text{M}$) of \textbf{BigANN10M}~\cite{DBLP:conf/icassp/JegouTDA11} (\texttt{base.1B}).
All vectors are stored in 32-bit floating point (FP32) under squared Euclidean (L2) distance.
Exact closed-ball ground-truth answers are computed in FP64 squared L2 distance and shared across all methods.

\begin{table}[t]
\caption{Dataset statistics.}\label{tab:datasets}
\centering\footnotesize
\setlength{\tabcolsep}{5.2pt}
\begin{tabular}{@{}lrrrl@{}}\toprule
Dataset & Base $n$ & $d$ & Queries & Type\\\midrule
SIFT1M & 1M & 128 & 10,000 & Image\\
GIST1M & 1M & 960 & 1,000 & Image\\
WIT1M & 1M & 2,048 & 1,000 & Image\\
YouTube Audio & 1M & 128 & 1,000 & Audio\\
BookCorpus & 1M & 1,024 & 1,000 & Text\\
arXiv & 2.74M & 4,096 & 1,000 & Text\\
BigANN10M & 2M--10M & 128 & 10,000 & Image\\\bottomrule
\end{tabular}
\end{table}

\smallskip\noindent\textbf{Evaluation Metrics.}
Following~\cite{xia2026}, for each query $q_i\in\mathcal{Q}$ with exact ground truth $A_i$ and returned set $\widehat{A}_i$, we compute $\mathrm{Recall}@k(q_i) = |A_i\cap\widehat{A}_i|/|A_i|$ and $\mathrm{Precision}@k(q_i) = |A_i\cap\widehat{A}_i|/|\widehat{A}_i|$ (defined as $1$ when both sets are empty and $0$ when only the denominator is empty), and report both metrics averaged over all queries.
Query efficiency is measured in queries per second (QPS) and single-thread latency (p50/p99); target QPS at $95\%$ or $99\%$ recall reports the highest QPS among tested configurations reaching that target without interpolation.
For indexing cost, build time sums all offline construction stages (NN-Descent, graph pruning, and \BMRC{} encoding for \PDG{}), while auxiliary space (in MB, $10^6$\,B) measures persistent index storage beyond the raw vectors $X$, excluding temporary query buffers.

\smallskip\noindent\textbf{Compared Methods.}
We compare \PDG{} against four representative high-dimensional baselines, with all methods computing exact FP32 SIMD L2 distances without approximate distance pruning:
(1)~\textbf{HNSW-SFT}~\cite{singh2003,malkov2020}: retrieves nearby candidates via HNSW and verifies reverse-neighbor membership via online forward searches.
(2)~\textbf{HNSW-RDT}~\cite{casanova2017,malkov2020}: combines HNSW candidate retrieval with random-dimension testing to reduce verification cost.
(3)~\textbf{HAMG}~\cite{song2024}: prunes candidates within bounded hops on a hierarchical approximate MRNG before online HNSW verification; we reimplement HAMG in C++ under the same framework for a fair comparison.
(4)~\textbf{HRNN}~\cite{xia2026}: the state-of-the-art hybrid graph index that pairs HNSW with an ordered approximate $k$NN graph and explicit reverse lists.
In our ablation studies (Exp-4), we also evaluate single-rank lifted graphs (\textsc{Lifted-Fixed}), uncompressed radii (\textsc{PDG-NoBMRC}), alternative radius compression schemes, and variants isolating graph construction and search scoring.

\smallskip\noindent\textbf{Parameter Settings.}
Building \PDG{} involves four main parameters: the maximum supported rank $K$, the initial NN-Descent candidate size $M$, the graph out-degree cap $\Delta_{\max}$, and the \BMRC{} bit width $b$.
By default, we set $K{=}128$, strict MRNG pruning ($\alpha{=}1.0$), $\Delta_{\max}{=}70$, $8$ fixed entry points, and $b{=}8$ with $m{=}8$ log-spaced endpoints (\textsc{BMRC-8bit}).
We use $M{=}150$ on SIFT1M, YouTube Audio, and BigANN10M, $M{=}300$ on GIST1M and BookCorpus, and $M{=}600$ on WIT1M and arXiv, running $12$ NN-Descent iterations by default ($16$ on the high-dimensional text datasets BookCorpus and arXiv).
For the baselines, all HNSW graphs use $M_{\mathrm{HNSW}}{=}16$ and $\mathit{ef}_c{=}400$; HAMG sets $C{=}8{,}000$ and $d_m{=}80$ following~\cite{xia2026}; and HRNN sets $K{=}128$ with $10$ rounds of KNNG refinement (compacted for static serving, while retaining mutable structures in Exp-5).
To trace throughput--recall curves, \PDG{} sweeps $41$ beam widths $\mathit{ef}\in[1,4{,}096]$; HRNN sweeps a unified $110$-point grid over $(\mathit{ef}, m, K')$ with local refinement around recall targets; HAMG sweeps $1$--$4$ hops with verification budgets up to $400$; and HNSW-SFT/RDT sweep candidate budgets from $10$ to $2{,}560$ with verification budget $200$.
For mixed-$k$ workloads (Exp-2), each method uses a single fixed configuration across all $10{,}000$ queries.

\smallskip\noindent\textbf{Experimental Environment.}
All methods are implemented in C++20, compiled with GCC 14.3 (\texttt{-O3 -march=native}, linked with Faiss 1.8.0), and run on a CentOS 7 server with an AMD Threadripper 3990X processor and 220\,GiB of memory.
Offline construction and main throughput measurements run on $48$ pinned physical cores, and all Exp-1 frontier and target-reaching points are additionally validated on a single dedicated core for per-query latency.

\subsection{Experimental Results}\label{sec:results}

\begin{figure*}[t!]
\centering
\includegraphics[width=\textwidth]{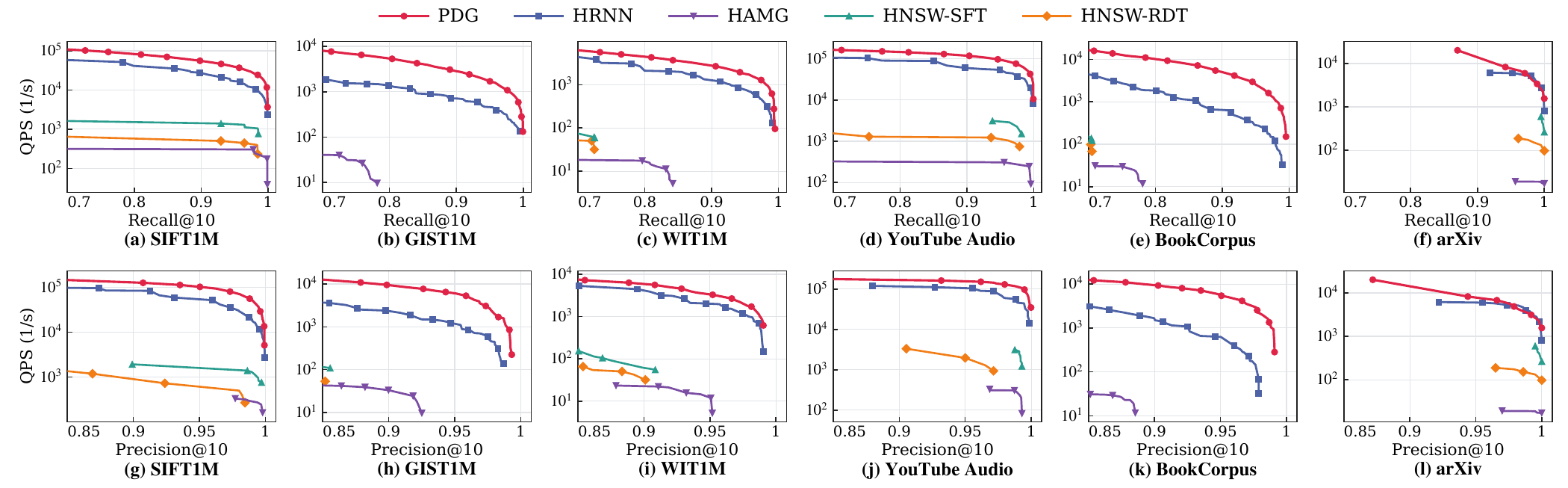}
\vspace{-4pt}
\captionof{figure}{Exp-1: Query performance across six datasets ($48$ cores): Recall@10 vs.\ QPS (top) and Precision@10 vs.\ QPS (bottom).}\label{fig:exp1_main}

\vspace{8pt}

\begin{minipage}[t]{0.485\textwidth}
\vspace{0pt}
\centering
\includegraphics[width=\linewidth]{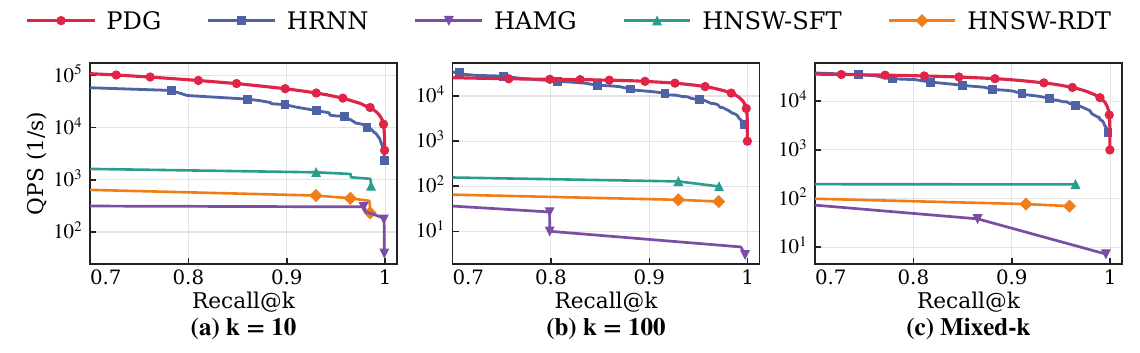}
\setlength{\abovecaptionskip}{2pt}
\captionof{figure}{Exp-2: Single-index performance on SIFT1M ($K{=}128$, $48$ cores) across $k\in\{10,100\}$ and mixed-$k$.}\label{fig:exp2_vark}
\end{minipage}\hfill
\begin{minipage}[t]{0.485\textwidth}
\vspace{0pt}
\centering\scriptsize
\setlength{\tabcolsep}{0pt}
\setlength{\abovecaptionskip}{0pt}
\setlength{\belowcaptionskip}{3pt}
\captionof{table}{Exp-1: Throughput gain and $1$-core latency (\PDG{}/HRNN) at Recall@10 $\ge 0.95$ and $0.99$.}\label{tab:exp1_1t}
\begin{tabular*}{\linewidth}{@{\extracolsep{\fill}}lrrrrr@{}}
\toprule
& \multicolumn{2}{c}{Gain @95\%} & @99\% & \multicolumn{2}{c}{1T Lat.\ @95\% (ms)} \\
\cmidrule(lr){2-3}\cmidrule(lr){4-4}\cmidrule(l){5-6}
Dataset & 48T & 1T & 1T & p50 & p99 \\
\midrule
SIFT1M & 2.20$\times$ & 2.01$\times$ & 2.47$\times$ & \textbf{0.34}/0.66 & \textbf{0.53}/1.26 \\
GIST1M & 3.73$\times$ & 3.55$\times$ & 4.07$\times$ & \textbf{3.21}/9.25 & \textbf{5.24}/36.29 \\
WIT1M & 2.28$\times$ & 2.31$\times$ & 4.28$\times$ & \textbf{2.40}/5.09 & \textbf{4.29}/15.24 \\
Audio & 1.94$\times$ & 1.92$\times$ & 2.06$\times$ & \textbf{0.16}/0.29 & \textbf{0.30}/0.81 \\
BookC. & 9.28$\times$ & 8.12$\times$ & 12.97$\times$ & \textbf{2.03}/13.45 & \textbf{4.63}/59.52 \\
arXiv & 1.13$\times$ & 0.92$\times$ & 0.74$\times$ & \textbf{0.52}/0.73 & 2.71/\textbf{1.20} \\
\bottomrule
\end{tabular*}
\end{minipage}
\end{figure*}

\smallskip\noindent\textbf{Exp-1: Query Performance Comparison.}
Fig.~\ref{fig:exp1_main} compares Recall@10 versus QPS (top) and Precision@10 versus QPS (bottom) across all six datasets at $k{=}10$.
\PDG{} consistently achieves the strongest accuracy--throughput trade-off on both metrics, outperforming HRNN on all six datasets at Recall@10 $\ge 0.95$ (from $1.13\times$ on arXiv and $2.20\times$ on SIFT1M up to $3.73\times$ on GIST1M and $9.28\times$ on BookCorpus), while surpassing HNSW-SFT ($11\times$--$31\times$), HNSW-RDT ($36\times$--$85\times$), and HAMG ($121\times$--$354\times$) by one to two orders of magnitude.
This gain stems from single-stage power-distance traversal (Sections~\ref{sec:nav_theory} and~\ref{sec:query_exec}), which aligns search priority directly with the R$k$NN condition and avoids both online forward verification and multi-proxy reverse-list scans.
The lead widens further on high-dimensional data and at Recall@10 $\ge 0.99$---reaching $4.2\times$ over HRNN on GIST1M and WIT1M and $13.6\times$ on BookCorpus ($438.5$ vs.\ $32.2$\,QPS), while remaining competitive on sparse $4096$D arXiv ($3{,}128$ vs.\ $3{,}767$\,QPS with $100\%$ pooled precision and $4.45\times$ less space)---because reverse-before-prune retains cross-cluster escape edges toward distant large-radius answers (Section~\ref{sec:decoupling_exp}), whereas HRNN must expand far more Euclidean proxies and reverse lists.
On Precision@10, the tight error bounds of \BMRC{} (Section~\ref{sec:bmrc}) keep false positives negligible: \PDG{} exceeds $99\%$ mean Precision@10 on every dataset, preserving $2.4\times$--$4.8\times$ higher throughput than HRNN on SIFT1M, YouTube Audio, and WIT1M while HRNN stays below $99\%$ on GIST1M ($98.7\%$) and BookCorpus ($97.9\%$).
Filter-and-verify baselines suffer from the mismatch between Euclidean proximity and reverse-neighbor membership, with HNSW-SFT/RDT stalling below $0.75$ recall and HAMG below $0.85$ on GIST1M, WIT1M, and BookCorpus.
Dedicated single-core validation confirms the same speedup trends ($1.92\times$--$8.12\times$ over HRNN across the five million-scale datasets) with $2.4\times$--$12.8\times$ lower p99 latency (Table~\ref{tab:exp1_1t}).

\smallskip\noindent\textbf{Exp-2: Varying-$k$ and Mixed-$k$ Search.}
Fig.~\ref{fig:exp2_vark} evaluates how effectively a single index handles varying-$k$ queries ($k\in\{10,100\}$) and a mixed-$k$ stream ($k_i \sim \mathrm{Unif}\{1,\dots,128\}$) on SIFT1M ($K{=}128$).
While throughput decreases for all methods as $k$ grows due to larger answer sets, \PDG{} consistently dominates every baseline across all three workloads using $4.36\times$ less auxiliary space than HRNN and maintaining over $99.6\%$ mean precision at $99\%$ recall.
Relative to HRNN, \PDG{} delivers $1.97\times$--$2.20\times$ higher throughput at $95\%$ recall and widens its lead at $99\%$ recall from $2.72\times$ ($k{=}10$) to $2.88\times$ ($k{=}100$) and $2.80\times$ (mixed-$k$).
Filter-and-verify baselines degrade far more sharply as $k$ increases because both candidate-set size and per-candidate forward verification cost grow rapidly: at $k{=}100$ and mixed-$k$, HNSW-SFT and HNSW-RDT stall below $97.1\%$ recall and trail \PDG{} by $98\times$--$366\times$ at $95\%$ recall, while HAMG requires $3$-hop expansion and drops to $4.5$--$7.2$\,QPS ($1{,}530\times$--$3{,}709\times$ slower than \PDG{}, with precision falling to $94.9\%$--$96.8\%$).
This gap reflects our unified navigation theory and \BMRC{} design (Sections~\ref{sec:nav_theory} and~\ref{sec:bmrc}): because all supported ranks share the same navigation geometry on one original-space graph, varying $k$ only switches the rank decoded in $O(1)$ time, while unbounded answer expansion (Section~\ref{sec:query_exec}) collects large result sets without inflating the search beam.

\smallskip\noindent\textbf{Exp-3: Index Construction and Space.}
Table~\ref{tab:space_time} compares offline build time and persistent auxiliary space across all six datasets at $K{=}128$.
\PDG{} cuts auxiliary space by $3.8\times$--$5.1\times$ relative to HRNN (e.g., $730.1$\,MB vs.\ $3{,}251.2$\,MB on arXiv), by $1.3\times$--$4.1\times$ relative to HAMG, and by over $2\times$ relative to uncompressed \textsc{PDG-NoBMRC}.
This compactness stems directly from replacing explicit reverse lists and multi-layer hierarchies with a single original-space graph (Section~\ref{sec:decoupling}) and fixed-size \BMRC{} records (Section~\ref{sec:bmrc}); even if HRNN omitted its full $K$-radius table for single-$k$ serving, its HNSW graph and explicit reverse lists alone remain over $2\times$ larger than \PDG{}.
Although HNSW itself occupies slightly less space and builds faster, it suffers severe recall and throughput degradation on R$k$NN queries (Exp-1).
For construction time, \PDG{} builds $10\times$--$39\times$ faster than HAMG across all six datasets, beats HRNN by $1.62\times$ on GIST1M, and stays within $1.06\times$--$1.76\times$ of HRNN on the remaining datasets, while \BMRC{} encoding adds negligible overhead (under $0.1$\,s on every million-scale dataset and $0.24$\,s on arXiv).

\begin{table}[t]
\caption{Exp-3: Build time (s, $48$ cores) and persistent auxiliary space (MB) at $K{=}128$.}\label{tab:space_time}
\centering\scriptsize
\setlength{\tabcolsep}{0pt}
\begin{tabular*}{\columnwidth}{@{\extracolsep{\fill}}lrrrrrrrr@{}}
\toprule
& \multicolumn{4}{c}{Build Time (s)} & \multicolumn{4}{c}{Aux.\ Space (MB)} \\
\cmidrule(r){2-5}\cmidrule(l){6-9}
Dataset & HNSW & HAMG & HRNN & \PDG{} & HNSW & HAMG & HRNN & \PDG{} \\
\midrule
SIFT1M & 92 & 1,896 & 122 & 173 & 192.2 & 406.9 & 1,188.6 & \textbf{272.7} \\
GIST1M & 745 & 14,471 & 839 & \textbf{517} & 192.2 & 400.2 & 1,188.6 & \textbf{303.8} \\
WIT1M & 1,110 & 36,540 & 1,190 & 1,257 & 192.2 & 427.3 & 1,188.6 & \textbf{309.6} \\
Audio & 69 & 6,990 & 101 & 179 & 192.2 & 949.1 & 1,188.6 & \textbf{233.8} \\
BookC. & 895 & 18,889 & 944 & 1,013 & 192.2 & 353.8 & 1,188.6 & \textbf{277.4} \\
arXiv & 4,998 & 87,868 & 5,698 & 8,771 & 517.5 & 1,069.1 & 3,251.2 & \textbf{730.1} \\
\bottomrule
\end{tabular*}
\end{table}

\begin{table}[t]
\caption{Exp-4a: Worst-case Recall drop (pp) vs.\ \textsc{PDG-NoBMRC} across $k\in\{1,10,100,128\}$, with \textsc{BMRC-8bit} worst Precision drop (pp), ambiguity (\%), and median QPS ratio.}\label{tab:bmrc_ablation}
\centering\scriptsize
\setlength{\tabcolsep}{0pt}
\begin{tabular*}{\columnwidth}{@{\extracolsep{\fill}}lrrrrrrr@{}}
\toprule
& \multicolumn{4}{c}{Worst $\Delta$Recall (pp)} & \multicolumn{3}{c}{\textsc{BMRC-8bit}} \\
\cmidrule(r){2-5}\cmidrule(l){6-8}
Dataset & 4b & Glb-8 & Eq-8 & \textbf{B-8} & $\Delta$Pr & Amb. & QPS \\
\midrule
SIFT1M & 0.64 & 0.43 & 0.33 & \textbf{0.06} & 0.04 & 0.003 & 0.97$\times$ \\
GIST1M & 0.85 & 0.24 & 0.30 & \textbf{0.05} & 0.01 & $<$0.001 & 1.01$\times$ \\
WIT1M & 0.59 & 0.34 & 0.37 & \textbf{0.22} & 0.02 & 0.002 & 1.01$\times$ \\
Audio & 0.60 & 0.24 & 0.11 & \textbf{0.07} & 0.05 & 0.006 & 0.97$\times$ \\
BookC. & 0.64 & 0.19 & 0.23 & \textbf{0.03} & 0.07 & $<$0.001 & 1.01$\times$ \\
arXiv & 0.42 & 0.30 & 0.00 & \textbf{0.00} & 0.00 & $<$0.001 & 1.00$\times$ \\
\bottomrule
\end{tabular*}
\end{table}

\begin{table}[t]
\caption{Exp-4b: Component ablation at Recall@10 $\ge 0.95$ ($48$ cores, QPS and auxiliary space; ``--'' marks $<95\%$ recall at $\mathit{ef}{=}4096$).}\label{tab:ablation}
\centering\scriptsize
\setlength{\tabcolsep}{0pt}
\begin{tabular*}{\columnwidth}{@{\extracolsep{\fill}}lrrrrr@{}}
\toprule
Variant & SIFT & GIST & WIT & Audio & Space (MB) \\
\midrule
\textsc{Lifted-Fixed-10} & 37,706 & 1,585 & 1,791 & 88,708 & 234--310 \\
\textsc{Lifted-Fixed-128} & 37,589 & 1,585 & 1,913 & 89,269 & 234--310 \\
\textsc{PDG-P2R-L2} & 10,777 & -- & -- & 41,639 & 234--259 \\
\textsc{PDG-P2R-Power} & 32,801 & 508 & 762 & 79,829 & 234--259 \\
\textsc{PDG-R2P-L2} & 22,208 & 277 & 438 & 66,306 & 234--310 \\
\textsc{PDG-NoBMRC} & 39,100 & 1,655 & 1,699 & 93,383 & 594--670 \\
\textbf{\PDG{}} (Full) & 36,819 & 1,699 & 1,717 & 88,979 & \textbf{234--310} \\
\bottomrule
\end{tabular*}
\end{table}

\smallskip\noindent\textbf{Exp-4: Effectiveness of \BMRC{} and Component Ablation.}
Table~\ref{tab:bmrc_ablation} compares \BMRC{} against global uniform encoding (\textsc{Global-8bit}) and equal-budget equidistant endpoints (\textsc{EquiAnchor-8bit}) across $k\in\{1,10,100,128\}$ on all six datasets.
Under the exact same $152$\,B/vector budget, \textsc{BMRC-8bit} limits worst-case recall loss to $0.00$--$0.22$\,pp while matching uncompressed \textsc{PDG-NoBMRC} speed ($0.97\times$--$1.01\times$), with boundary ambiguity below $0.007\%$.
This gap validates our log-spaced segment design (Section~\ref{sec:bmrc}): dense early endpoints track the steep initial rise of high-dimensional $k$-NN radii far better than uniform endpoints, and the resulting tight bounds (Theorem~\ref{thm:bmrc}) keep traversal well within the error tolerance of power-distance navigation (Corollary~\ref{cor:err_residual}).
Using $4$-bit codes further shrinks storage to $92$\,B/vector, but its wider intervals incur noticeably larger drops ($0.42$--$0.85$\,pp) without exact boundary verification.

Table~\ref{tab:ablation} isolates each architectural component of \PDG{} at Recall@10 $\ge 0.95$.
First, \PDG{} matches the throughput of rank-specific lifted graphs (\textsc{Lifted-Fixed-10} and \textsc{Lifted-Fixed-128}) within $0.90\times$--$1.07\times$ using one shared original-space graph, directly corroborating our unified navigation analysis (Section~\ref{sec:nav_theory}).
Second, pairing reverse-before-prune (\textsc{R2P}) with power-distance scoring is essential in high dimensions: a standard prune-then-reverse graph under Euclidean search (\textsc{PDG-P2R-L2}) fails to reach $95\%$ recall on GIST1M and WIT1M, and enabling either component alone remains $2.25\times$--$6.14\times$ slower than full \PDG{} on these two datasets (even when \textsc{PDG-P2R-Power} doubles its candidate pool to $2M$, \PDG{} stays $2.09\times$--$3.28\times$ faster).
Finally, replacing raw FP32 radii (\textsc{PDG-NoBMRC}) with \textsc{BMRC-8bit} cuts auxiliary space by over $2\times$ at virtually identical speed ($0.94\times$--$1.03\times$), while unbounded answer expansion (Section~\ref{sec:query_exec}) avoids truncating large result sets without inflating the search beam (yielding $1.02\times$--$1.06\times$ higher throughput than bounded expansion on SIFT1M at $k\in\{10,100\}$).

\begin{figure}[t]
\centering
\includegraphics[width=\columnwidth]{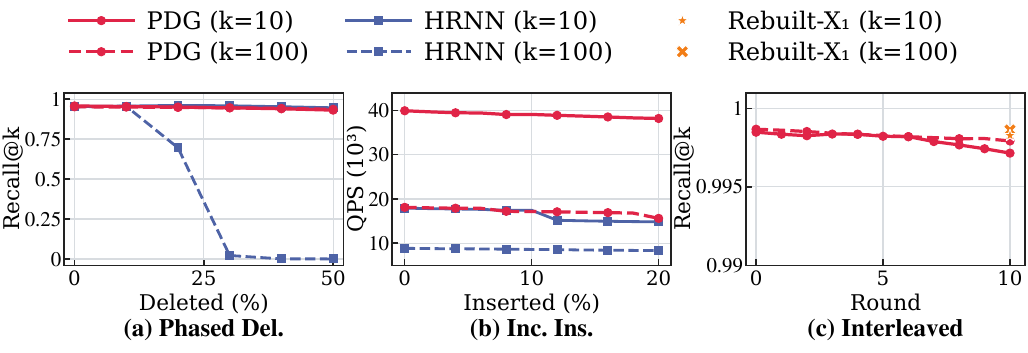}
\caption{Exp-5: Dynamic maintenance on SIFT1M ($K{=}128$, $48$ cores): (a)~phased deletion ($10\%$--$50\%$), (b)~incremental insertion ($800\text{K}\to 1\text{M}$), and (c)~$160\text{K}$ interleaved updates vs.\ \textsc{Rebuilt}-$X_1$.}\label{fig:exp5_dyn}
\Description{Single-column three-panel figure comparing PDG and HRNN on phased deletion recall, incremental insertion throughput at 95 percent recall, and PDG recall stability across 10 interleaved update rounds.}
\end{figure}

\begin{table}[t]
\caption{Exp-5: End-state query accuracy, $48$-core QPS (at Recall $\ge 0.95$ for 5a/5b; fixed $\mathit{ef}$ for 5c), and mutable auxiliary space (static space for \textsc{Rebuilt}-$X_1$). ``--'' marks failure to reach $95\%$ recall.}\label{tab:dynamic}
\centering\scriptsize
\setlength{\tabcolsep}{0pt}
\begin{tabular*}{\columnwidth}{@{\extracolsep{\fill}}llrrrr@{}}
\toprule
Workload & Method & Rec.\ (\%) & Prec.\ (\%) & QPS & Space (MB) \\
\midrule
5a: 50\% Del ($k{=}10$) & HRNN & 96.66 & 99.55 & 15,526 & 1,782.8 \\
5a: 50\% Del ($k{=}10$) & \PDG{} & 95.81 & \textbf{99.70} & \textbf{31,653} & \textbf{292.7} \\
5a: 50\% Del ($k{=}100$) & HRNN & 0.02 & -- & -- & 1,782.8 \\
5a: 50\% Del ($k{=}100$) & \PDG{} & \textbf{96.04} & \textbf{99.77} & \textbf{11,883} & \textbf{292.7} \\
\midrule
5b: $+$20\% Ins ($k{=}10$) & HRNN & 95.37 & 86.97 & 14,839 & 2,864.7 \\
5b: $+$20\% Ins ($k{=}10$) & \PDG{} & 95.00 & \textbf{99.40} & \textbf{38,174} & \textbf{368.4} \\
5b: $+$20\% Ins ($k{=}100$) & HRNN & 95.23 & 93.69 & 8,335 & 2,864.7 \\
5b: $+$20\% Ins ($k{=}100$) & \PDG{} & \textbf{95.75} & \textbf{99.75} & \textbf{15,609} & \textbf{368.4} \\
\midrule
5c: 160K Mix ($k{=}10$) & \PDG{} & 99.72 & 99.90 & 12,488 & 335.3 \\
5c: 160K Mix ($k{=}10$) & \textsc{Rebuilt}-$X_1$ & 99.83 & 99.92 & 12,326 & 216.9 \\
5c: 160K Mix ($k{=}100$) & \PDG{} & 99.79 & 99.47 & 5,640 & 335.3 \\
5c: 160K Mix ($k{=}100$) & \textsc{Rebuilt}-$X_1$ & 99.86 & 99.67 & 5,630 & 216.9 \\
\bottomrule
\end{tabular*}
\end{table}

\smallskip\noindent\textbf{Exp-5: Dynamic Updates.}
Fig.~\ref{fig:exp5_dyn} and Table~\ref{tab:dynamic} evaluate dynamic maintenance on SIFT1M ($K{=}128$) across three workloads: phased deletion (5a, removing $10\%$--$50\%$ of $1\text{M}$ vectors), incremental insertion (5b, inserting $200\text{K}$ vectors in $10$ batches onto an $800\text{K}$ base), and continuous interleaved updates (5c, $10$ rounds of $8{,}000$ insertions and $8{,}000$ deletions totaling $160\text{K}$ operations without compaction, using $\mathit{ef}_{\mathrm{upd}}{=}512$ and local refresh budget $256$).
Under phased deletion (Fig.~\ref{fig:exp5_dyn}(a)), HRNN removes deleted entries from its stored $K$-NN lists without refilling truncated neighborhoods, shrinking the median surviving list length from $128$ to $64$ at $50\%$ deletion; consequently, all remaining objects become unservable at $k{=}100$ and HRNN's Recall@100 collapses from $95.1\%$ to $0.02\%$.
By locally refreshing affected objects' radii (Algorithm~\ref{alg:dynamic}), \PDG{} sustains over $95.8\%$ recall and $99.7\%$ precision at both $k{=}10$ and $k{=}100$ through $50\%$ deletion, preserving $2.04\times$ higher $k{=}10$ throughput and $6.09\times$ smaller dynamic memory than HRNN, at the cost of $12.6$--$20.3$\,ms per deletion for neighborhood repair (vs.\ HRNN's sub-millisecond lazy list removal).
Under incremental insertion (Fig.~\ref{fig:exp5_dyn}(b)), HRNN's mutable auxiliary memory swells to $2{,}864.7$\,MB ($7.78\times$ \PDG{}), while missed affected-set updates leave stale overestimated radii that steadily degrade Precision@10 from $99.2\%$ to $87.0\%$ after $+20\%$ insertions.
In contrast, \PDG{} completes single-threaded insertions in $3.86$\,ms on average ($6.16$\,ms p99 vs.\ HRNN's $12.4$\,ms mean and $23.4$\,ms p99, plus $9.7$--$12.6$\,s per-batch CSR rebuild pauses), retaining $99.4\%$ Precision@10 while delivering $2.57\times$ ($k{=}10$) and $1.87\times$ ($k{=}100$) higher throughput.

Because \PDG{} eliminates materialized reverse lists and isolates per-object \BMRC{} records (Section~\ref{sec:dynamic}), it directly supports $160\text{K}$ continuous interleaved insertions and deletions (replacing $9.47\%$ of the initial base set), whereas HRNN handles insertions and lazy deletions only in separate phases.
Each insertion averages $4.08$\,ms and each deletion $12.15$\,ms, updating $128.0$ objects per deletion on average---matching the theoretical expectation $K{=}128$---and exact audits over $400$ sampled operations confirm $99.8\%$ (insertion) and $99.6\%$ (deletion) affected-set recall.
As Fig.~\ref{fig:exp5_dyn}(c) and Table~\ref{tab:dynamic} show, recall, precision, and throughput remain stable across all ten rounds and closely match a fresh rebuild (\textsc{Rebuilt}-$X_1$), confirming that local refreshes prevent noticeable radius drift.

\begin{figure}[t]
\centering
\includegraphics[width=\columnwidth]{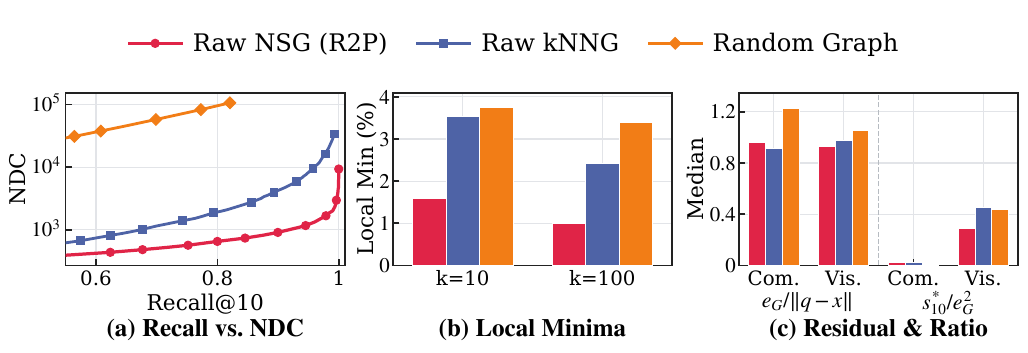}
\caption{Exp-6: Equal-degree topology control on SIFT1M ($29.15$ mean out-degree): (a)~Recall vs.\ NDC ($k{=}10$); (b)~positive-score local minima incidence; (c)~median $e_G/\norm{q-x}$ and $s_{10}^*/e_G^2$.}\label{fig:exp6_residual}
\Description{Single-column three-panel figure comparing Raw NSG, Raw kNNG, and Random Graph on Recall versus NDC, positive local minima incidence, and median ray residual and tightness ratios.}
\end{figure}

\smallskip\noindent\textbf{Exp-6: Navigation Analysis.}
To validate our navigation theory (Section~\ref{sec:nav_theory}), Fig.~\ref{fig:exp6_residual} compares \textsc{Raw NSG} (reverse-before-prune), \textsc{Raw kNNG}, and \textsc{Random Graph} on SIFT1M under strictly matched edge count ($29.15$ mean out-degree), radii, entry points, and connectivity backbone.
Along actual search trajectories, \textsc{Raw NSG} encounters $2.21\times$ ($k{=}10$) and $2.46\times$ ($k{=}100$) fewer positive-score local minima than \textsc{Raw kNNG}, maintains a smaller empirical score-to-residual ratio $s_k^*/e_G^2$ ($0.29$ vs.\ $0.45$ at $k{=}10$), and achieves $7.28\times$ higher throughput at $95\%$ recall and $15.7\times$ higher throughput at $99\%$ recall ($k{=}10$).
\textsc{Random Graph} stalls below $82.1\%$ recall even at maximum beam width.
Interestingly, at fixed shared vertices, \textsc{Raw kNNG} yields a slightly smaller normalized ray residual $e_G/\norm{q-x}$ ($0.91$ vs.\ $0.96$); similarly, relaxing MRNG pruning $\alpha$ from $1.0$ to $1.2$ on GIST1M nearly doubles the edge count ($68.6\text{M}$ vs.\ $36.9\text{M}$) yet caps maximum recall at $93.6\%$ (vs.\ $99.95\%$ at $\alpha{=}1.0$).
Thus, local ray coverage (Theorem~\ref{thm:residual}) must be paired with long-range cross-cluster links---precisely what strict MRNG pruning with reverse-before-prune provides (Section~\ref{sec:decoupling_exp}).

\begin{figure}[t]
\centering
\includegraphics[width=\columnwidth]{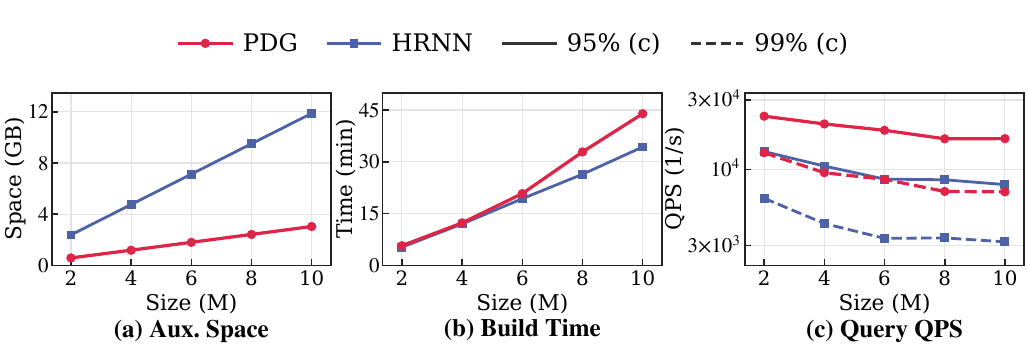}
\caption{Exp-7: Scalability on BigANN ($2\text{M}$--$10\text{M}$, $K{=}128$, $k{=}10$, $48$ cores): (a)~serving auxiliary space; (b)~build time; (c)~query throughput at $95\%$ and $99\%$ recall.}\label{fig:exp7_scalability}
\Description{Single-column three-panel scalability plot comparing PDG and HRNN on BigANN from 2M to 10M vectors across auxiliary space, build time, and query throughput.}
\end{figure}

\smallskip\noindent\textbf{Exp-7: Scalability.}
Fig.~\ref{fig:exp7_scalability} evaluates scalability across five nested BigANN prefixes ($2\text{M}$--$10\text{M}$ vectors, $K{=}128$, $k{=}10$) against HRNN.
Both auxiliary space and build time scale linearly with dataset size.
At $10\text{M}$ vectors, \PDG{} requires $3.04$\,GB of auxiliary space (split evenly between the graph and \BMRC{}), remaining $3.91\times$--$4.10\times$ more compact than HRNN ($11.89$\,GB at $10\text{M}$) across all five scales.
Construction completes in $43.9$\,min at $10\text{M}$ ($1.28\times$ HRNN's $34.3$\,min, with \BMRC{} encoding taking under $0.8$\,s).
For query processing, \PDG{} degrades smoothly and sublinearly---retaining $70.2\%$ of its $2\text{M}$ throughput at $10\text{M}$ under $95\%$ recall---while consistently outperforming HRNN by $1.75\times$--$2.16\times$ at $95\%$ recall and $2.05\times$--$2.54\times$ at $99\%$ recall across all scales.

\begin{figure}[t]
\centering
\includegraphics[width=\columnwidth]{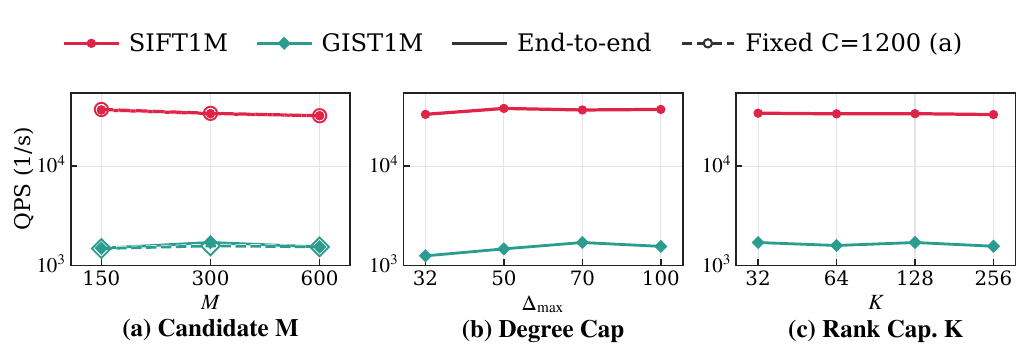}
\caption{Exp-8: Parameter sensitivity on SIFT1M and GIST1M ($k{=}10$, $48$ cores, Recall@10 $\ge 0.95$): (a)~candidate pool $M$ (end-to-end vs.\ fixed $C{=}1200$ source); (b)~degree cap $\Delta_{\max}$; (c)~rank capacity $K$ ($M{=}300$).}\label{fig:exp8_sens}
\Description{Single-column three-panel parameter sensitivity figure showing 95 percent recall QPS on SIFT1M and GIST1M as functions of candidate pool M, out-degree cap Delta_max, and rank capacity K.}
\end{figure}

\smallskip\noindent\textbf{Exp-8: Parameter Sensitivity.}
Fig.~\ref{fig:exp8_sens} evaluates the sensitivity of \PDG{} to its three build-time hyperparameters---candidate pool size $M$, out-degree cap $\Delta_{\max}$, and rank capacity $K$---on SIFT1M and GIST1M ($k{=}10$, Recall@10 $\ge 0.95$).
First, varying $M \in \{150, 300, 600\}$ (Fig.~\ref{fig:exp8_sens}(a)) reflects the intrinsic dimensionality of each dataset: $M{=}150$ is already optimal on $128$D SIFT1M (larger $M$ slightly raises out-degree and distance counts), whereas $960$D GIST1M benefits from $M{=}300$ ($1.14\times$ faster than $M{=}150$ at $95\%$ recall and $1.19\times$ at $99\%$) before saturating at $M{=}600$ ($1.70\times$ longer build time without throughput gain).
Truncating prefixes from a shared $C{=}1200$ candidate pool produces the same trend (dashed curves), confirming that this trade-off stems from graph topology rather than radius estimation noise.
Second, capping out-degree too tightly at $\Delta_{\max}{=}32$ (Fig.~\ref{fig:exp8_sens}(b)) clips reverse escape edges and reduces $99\%$-recall throughput by $1.34\times$ (SIFT1M) and $1.76\times$ (GIST1M) relative to $\Delta_{\max}{=}70$, whereas $\Delta_{\max}{=}70$ already matches $\Delta_{\max}{=}100$ within $9\%$ at lower space and under $1\%$ build-time difference.
Third, scaling rank capacity $K \in \{32, 64, 128, 256\}$ at fixed $M{=}300$ (Fig.~\ref{fig:exp8_sens}(c)) increases auxiliary space linearly as predicted by Eq.~\eqref{eq:bmrc_space} ($183$--$416$\,MB on SIFT1M; $202$--$435$\,MB on GIST1M) while keeping build time within $6\%$ and $k{=}10$ throughput virtually flat (within $3.1\%$ on SIFT1M and $8.3\%$ on GIST1M), confirming that larger $K$ adds negligible online overhead.
\section{Related Work}\label{sec:related}

\noindent\textbf{Reverse Nearest Neighbor Search.}
Korn and Muthukrishnan~\cite{korn2000} introduced R$k$NN influence sets and reverse-neighbor relationship for dynamic updates, and Figueroa and Paredes~\cite{DBLP:conf/sisap/FigueroaP09} studied maintaining $k$NN graphs via direct and reverse queries.
Low-dimensional and metric-space indexes rely on geometric pruning and precomputed radii, including RdNN-tree~\cite{yang2001}, TPL~\cite{tao2004}, metric bounds~\cite{achtert2006}, star-shaped Influence Zones~\cite{cheema2011}, and SLICE~\cite{yang2014}.
For variable-$k$ approximate R$k$NN in metric spaces, Achtert et al.~\cite{achtert2006,achtert2006cikm} fit parametric curves to each object's $k$-NN distances (with conservative bounds in~\cite{achtert2006}), whereas ERkNN~\cite{xia2005} estimates local $k$-NN distances statistically.
\BMRC{} avoids parametric curve fitting by storing fixed-size records with log-spaced segment endpoints and intra-segment codes.
This layout supports $O(1)$ random-access decoding during graph traversal and local updates.
In high dimensions, SFT~\cite{singh2003} and RDT~\cite{casanova2017} combine candidate filtering with online verification, while Arthur and Oudot~\cite{arthur2010} pair radius grouping with LSH for $k{=}1$.
Recent graph methods still navigate by Euclidean distance.
HAMG~\cite{song2024} prunes candidates within bounded hops on a hierarchical approximate MRNG before online verification, whereas HRNN~\cite{xia2026} scans explicit reverse lists attached to nearby HNSW proxies.
By contrast, \PDG{} navigates a single original-space graph directly by power distance without reverse lists, compresses radii with \BMRC{}, and supports interleaved insertions and deletions without rebuilding reverse lists.

\smallskip\noindent\textbf{Power Diagrams and Non-Metric Proximity Graphs.}
Power diagrams~\cite{aurenhammer1987}, Euclidean lifting~\cite{levy2015}, and lifted region indexes (e.g., Precinct) motivate our power-distance formulation.
However, explicitly indexing lifted points ties the graph topology to a fixed $k$ and lifting radius $R$.
A similar issue arises in maximum inner product search (MIPS).
Morozov and Babenko~\cite{morozov2018nonmetric} observed that explicit Euclidean lifting can degrade graph navigation.
Subsequent work avoids naive lifting by combining inner-product and Euclidean metrics (MAG~\cite{chen2025mag}) or establishing query-scaled Euclidean equivalence (PSP~\cite{DBLP:journals/pvldb/ChenFWKGZNZ25}).
Unlike fixed inner-product retrieval, varying-$k$ R$k$NN depends on per-object radii that change with $k$.
We prove that all $k\le K$ share the same affine family of functions whose local minima are bounded by an original-space ray residual.
A single original-space graph therefore replaces lifted graphs altogether.

\smallskip\noindent\textbf{Graph-Based ANNS and Generalized Vector Search.}
Proximity graphs such as NN-Descent~\cite{dong2011}, PANNG~\cite{DBLP:conf/sisap/Iwasaki16}, HNSW~\cite{malkov2020}, NSG~\cite{fu2019}, and Vamana~\cite{diskann2019} dominate high-dimensional ANNS~\cite{aumuller2020,wang2021}.
Approximate distance-comparison methods such as ADSampling~\cite{gao2023adsampling} and RaBitQ~\cite{gao2024rabitq} further accelerate vector scoring and are orthogonal to our index.
Unlike PANNG's shortcut pruning of bi-directed $k$NN graphs for forward search, \PDG{} applies reverse-before-prune MRNG selection to retain escape edges toward distant large-radius answers.
For variable-size forward range search on proximity graphs, Manohar et al.~\cite{DBLP:journals/corr/abs-2502-13245} expand discovered matches beyond the fixed beam width.
\PDG{} pairs this unbounded expansion with per-object power-distance scoring in one traversal.
Finally, filtered and generalized graph indexes typically maintain active edge ranges or multi-vector links, including DEG~\cite{yin2025}, GEM~\cite{tian2026gem}, UNIFY~\cite{unify2025}, iRangeGraph~\cite{irange2024}, RNSG~\cite{zou2026}, and URNG~\cite{liang2026}.
For varying-$k$ R$k$NN, our analysis and experiments show that one original-space graph avoids $k$-dependent edge ranges.
\section{Conclusion}\label{sec:conclusion}

We presented \PDG{}, a compact single-graph index for high-dimensional approximate R$k$NN search.
Our analysis of exact $k$-NN power-distance fields in the original space proves steady radial decrease across all $k\le K$, an error-tolerant navigation residual bound, and reverse $K$-NN inclusion for distant large-radius answers.
\PDG{} translates these properties into a reverse-before-prune original-space graph paired with Bounded Monotonic Radius Compression (\BMRC{}), where each object keeps an independent radius record with $O(1)$ bounded-error decoding.
At query time, a single power-distance traversal with unbounded answer expansion handles arbitrary-$k$ queries.
Because \PDG{} stores no explicit reverse lists, it reuses this search routine to support insertions and deletions in any order via local radius refreshes.
On million-scale and 10M-scale benchmarks, \PDG{} achieves strong query throughput across fixed and varying-$k$ workloads with a much smaller auxiliary memory footprint, sustains high accuracy under dynamic updates, and scales linearly in space and build time.
Future work includes concurrent updates with online graph compaction, as well as extensions to bichromatic R$k$NN queries and non-Euclidean metrics.
\clearpage
\bibliographystyle{ACM-Reference-Format}
\bibliography{references}

@article{youtube2016,
  author  = {Sami Abu{-}El{-}Haija and Nisarg Kothari and Joonseok Lee and Paul Natsev and George Toderici and Balakrishnan Varadarajan and Sudheendra Vijayanarasimhan},
  title   = {YouTube-8M: {A} Large-Scale Video Classification Benchmark},
  journal = {CoRR},
  volume  = {abs/1609.08675},
  year    = {2016}
}

@inproceedings{achtert2006cikm,
  author    = {Elke Achtert and Christian B{\"{o}}hm and Peer Kr{\"{o}}ger and Peter Kunath and Alexey Pryakhin and Matthias Renz},
  title     = {Approximate reverse k-nearest neighbor queries in general metric spaces},
  booktitle = {{CIKM}},
  pages     = {788--789},
  year      = {2006}
}

@inproceedings{achtert2006,
  author    = {Elke Achtert and Christian B{\"{o}}hm and Peer Kr{\"{o}}ger and Peter Kunath and Alexey Pryakhin and Matthias Renz},
  title     = {Efficient reverse k-nearest neighbor search in arbitrary metric spaces},
  booktitle = {{SIGMOD}},
  pages     = {515--526},
  year      = {2006}
}

@article{arthur2010,
  author  = {David Arthur and Steve Y. Oudot},
  title   = {Reverse Nearest Neighbors Search in High Dimensions using Locality-Sensitive Hashing},
  journal = {CoRR},
  volume  = {abs/1011.4955},
  year    = {2010}
}

@article{aumuller2020,
  author  = {Martin Aum{\"{u}}ller and Erik Bernhardsson and Alexander John Faithfull},
  title   = {ANN-Benchmarks: {A} benchmarking tool for approximate nearest neighbor algorithms},
  journal = {Inf. Syst.},
  volume  = {87},
  year    = {2020}
}

@article{aurenhammer1987,
  author  = {Franz Aurenhammer},
  title   = {Power Diagrams: Properties, Algorithms and Applications},
  journal = {{SIAM} J. Comput.},
  volume  = {16},
  number  = {1},
  pages   = {78--96},
  year    = {1987}
}

@article{bryant2018,
  author  = {Avory Bryant and Krzysztof J. Cios},
  title   = {{RNN-DBSCAN:} {A} Density-Based Clustering Algorithm Using Reverse Nearest Neighbor Density Estimates},
  journal = {{IEEE} Trans. Knowl. Data Eng.},
  volume  = {30},
  number  = {6},
  pages   = {1109--1121},
  year    = {2018}
}

@article{casanova2017,
  author  = {Guillaume Casanova and Elias Englmeier and Michael E. Houle and Peer Kr{\"{o}}ger and Michael Nett and Erich Schubert and Arthur Zimek},
  title   = {Dimensional Testing for Reverse k-Nearest Neighbor Search},
  journal = {Proc. {VLDB} Endow.},
  volume  = {10},
  number  = {7},
  pages   = {769--780},
  year    = {2017}
}

@inproceedings{cheema2011,
  author    = {Muhammad Aamir Cheema and Xuemin Lin and Wenjie Zhang and Ying Zhang},
  title     = {Influence zone: Efficiently processing reverse k nearest neighbors queries},
  booktitle = {{ICDE}},
  pages     = {577--588},
  year      = {2011}
}

@inproceedings{chen2025mag,
  author    = {Tingyang Chen and Cong Fu and Xiangyu Ke and Yunjun Gao and Yabo Ni and Anxiang Zeng},
  title     = {Stitching Inner Product and Euclidean Metrics for Topology-aware Maximum Inner Product Search},
  booktitle = {{SIGIR}},
  pages     = {2341--2350},
  year      = {2025}
}

@inproceedings{dong2011,
  author    = {Wei Dong and Moses Charikar and Kai Li},
  title     = {Efficient k-nearest neighbor graph construction for generic similarity measures},
  booktitle = {{WWW}},
  pages     = {577--586},
  year      = {2011}
}

@article{fu2019,
  author  = {Cong Fu and Chao Xiang and Changxu Wang and Deng Cai},
  title   = {Fast Approximate Nearest Neighbor Search With The Navigating Spreading-out Graph},
  journal = {Proc. {VLDB} Endow.},
  volume  = {12},
  number  = {5},
  pages   = {461--474},
  year    = {2019}
}

@article{gao2023adsampling,
  author  = {Jianyang Gao and Cheng Long},
  title   = {High-Dimensional Approximate Nearest Neighbor Search: with Reliable and Efficient Distance Comparison Operations},
  journal = {Proc. {ACM} Manag. Data},
  volume  = {1},
  number  = {2},
  pages   = {137:1--137:27},
  year    = {2023}
}

@article{gao2024rabitq,
  author  = {Jianyang Gao and Cheng Long},
  title   = {RaBitQ: Quantizing High-Dimensional Vectors with a Theoretical Error Bound for Approximate Nearest Neighbor Search},
  journal = {Proc. {ACM} Manag. Data},
  volume  = {2},
  number  = {3},
  pages   = {167},
  year    = {2024}
}

@inproceedings{diskann2019,
  author    = {Suhas Jayaram Subramanya and Fnu Devvrit and Harsha Vardhan Simhadri and Ravishankar Krishnaswamy and Rohan Kadekodi},
  title     = {DiskANN: Fast Accurate Billion-point Nearest Neighbor Search on a Single Node},
  booktitle = {{NeurIPS}},
  pages     = {13748--13758},
  year      = {2019}
}

@inproceedings{korn2000,
  author    = {Flip Korn and S. Muthukrishnan},
  title     = {Influence Sets Based on Reverse Nearest Neighbor Queries},
  booktitle = {{SIGMOD}},
  pages     = {201--212},
  year      = {2000}
}

@article{unify2025,
  author  = {Anqi Liang and Pengcheng Zhang and Bin Yao and Zhongpu Chen and Yitong Song and Guangxu Cheng},
  title   = {{UNIFY:} Unified Index for Range Filtered Approximate Nearest Neighbors Search},
  journal = {Proc. {VLDB} Endow.},
  volume  = {18},
  number  = {4},
  pages   = {1118--1130},
  year    = {2024}
}

@article{liang2026,
  author  = {Siyuan Liang and Ziqi Yin and Qi Zhang and Rong{-}Hua Li and Guoren Wang and Kaiwen Xue and Daiyin Wang and Xubin Li},
  title   = {Efficient Graph Indexing for Interval-Aware Vector Search},
  journal = {CoRR},
  volume  = {abs/2606.11789},
  year    = {2026}
}

@article{lowe2004,
  author  = {David G. Lowe},
  title   = {Distinctive Image Features from Scale-Invariant Keypoints},
  journal = {Int. J. Comput. Vis.},
  volume  = {60},
  number  = {2},
  pages   = {91--110},
  year    = {2004}
}

@article{levy2015,
  author  = {Bruno L{\'e}vy},
  title   = {A Numerical Algorithm for L2 Semi-Discrete Optimal Transport in 3D},
  journal = {ESAIM: M2AN},
  volume  = {49},
  number  = {6},
  pages   = {1693--1715},
  year    = {2015}
}

@article{malkov2020,
  author  = {Yury A. Malkov and Dmitry A. Yashunin},
  title   = {Efficient and Robust Approximate Nearest Neighbor Search Using Hierarchical Navigable Small World Graphs},
  journal = {{IEEE} Trans. Pattern Anal. Mach. Intell.},
  volume  = {42},
  number  = {4},
  pages   = {824--836},
  year    = {2020}
}

@inproceedings{morozov2018nonmetric,
  author    = {Stanislav Morozov and Artem Babenko},
  title     = {Non-metric Similarity Graphs for Maximum Inner Product Search},
  booktitle = {{NeurIPS}},
  pages     = {4726--4735},
  year      = {2018}
}

@article{oliva2001,
  author  = {Aude Oliva and Antonio Torralba},
  title   = {Modeling the Shape of the Scene: {A} Holistic Representation of the Spatial Envelope},
  journal = {Int. J. Comput. Vis.},
  volume  = {42},
  number  = {3},
  pages   = {145--175},
  year    = {2001}
}

@article{pan2024,
  author  = {James Jie Pan and Jianguo Wang and Guoliang Li},
  title   = {Survey of vector database management systems},
  journal = {{VLDB} J.},
  volume  = {33},
  number  = {5},
  pages   = {1591--1615},
  year    = {2024}
}

@inproceedings{singh2003,
  author    = {Amit Singh and Hakan Ferhatosmanoglu and Ali Saman Tosun},
  title     = {High dimensional reverse nearest neighbor queries},
  booktitle = {{CIKM}},
  pages     = {91--98},
  year      = {2003}
}

@inproceedings{song2024,
  author    = {Yitong Song and Kai Wang and Bin Yao and Zhida Chen and Jiong Xie and Feifei Li},
  title     = {Efficient Reverse k Approximate Nearest Neighbor Search Over High-Dimensional Vectors},
  booktitle = {{ICDE}},
  pages     = {4262--4274},
  year      = {2024}
}

@inproceedings{wit2021,
  author    = {Krishna Srinivasan and Karthik Raman and Jiecao Chen and Michael Bendersky and Marc Najork},
  title     = {{WIT:} Wikipedia-based Image Text Dataset for Multimodal Multilingual Machine Learning},
  booktitle = {{SIGIR}},
  pages     = {2443--2449},
  year      = {2021}
}

@inproceedings{tao2004,
  author    = {Yufei Tao and Dimitris Papadias and Xiang Lian},
  title     = {Reverse kNN Search in Arbitrary Dimensionality},
  booktitle = {{VLDB}},
  pages     = {744--755},
  year      = {2004}
}

@article{tian2026gem,
  author  = {Yao Tian and Zhoujin Tian and Xi Zhao and Ruiyuan Zhang and Xiaofang Zhou},
  title   = {{GEM:} {A} Native Graph-based Index for Multi-Vector Retrieval},
  journal = {Proc. {ACM} Manag. Data},
  volume  = {4},
  number  = {3},
  pages   = {188:1--188:27},
  year    = {2026}
}

@article{wang2021,
  author  = {Mengzhao Wang and Xiaoliang Xu and Qiang Yue and Yuxiang Wang},
  title   = {A Comprehensive Survey and Experimental Comparison of Graph-Based Approximate Nearest Neighbor Search},
  journal = {Proc. {VLDB} Endow.},
  volume  = {14},
  number  = {11},
  pages   = {1964--1978},
  year    = {2021}
}

@inproceedings{xia2005,
  author    = {Chenyi Xia and Wynne Hsu and Mong{-}Li Lee},
  title     = {ERkNN: efficient reverse k-nearest neighbors retrieval with local kNN-distance estimation},
  booktitle = {{CIKM}},
  pages     = {533--540},
  year      = {2005}
}

@article{xia2026,
  author  = {Wenxuan Xia and Mingyu Yang and Wentao Li and Wei Wang},
  title   = {{HRNN}: A Hybrid Graph Index for Efficient Reverse $k$-Nearest Neighbor Search on High-Dimensional Vectors},
  journal = {Proc. {VLDB} Endow.},
  volume  = {20},
  number  = {4},
  pages   = {1024--1037},
  year    = {2026}
}

@article{irange2024,
  author  = {Yuexuan Xu and Jianyang Gao and Yutong Gou and Cheng Long and Christian S. Jensen},
  title   = {iRangeGraph: Improvising Range-dedicated Graphs for Range-filtering Nearest Neighbor Search},
  journal = {Proc. {ACM} Manag. Data},
  volume  = {2},
  number  = {6},
  pages   = {239:1--239:26},
  year    = {2024}
}

@inproceedings{yang2001,
  author    = {Congjun Yang and King{-}Ip (David) Lin},
  title     = {An Index Structure for Efficient Reverse Nearest Neighbor Queries},
  booktitle = {{ICDE}},
  pages     = {485--492},
  year      = {2001}
}

@inproceedings{yang2014,
  author    = {Shiyu Yang and Muhammad Aamir Cheema and Xuemin Lin and Ying Zhang},
  title     = {{SLICE:} Reviving regions-based pruning for reverse k nearest neighbors queries},
  booktitle = {{ICDE}},
  pages     = {760--771},
  year      = {2014}
}

@article{yin2025,
  author  = {Ziqi Yin and Jianyang Gao and Pasquale Balsebre and Gao Cong and Cheng Long},
  title   = {{DEG:} Efficient Hybrid Vector Search Using the Dynamic Edge Navigation Graph},
  journal = {Proc. {ACM} Manag. Data},
  volume  = {3},
  number  = {1},
  pages   = {29:1--29:28},
  year    = {2025}
}

@article{zou2026,
  author  = {Zhiqiu Zou and Ziqi Yin and Rong{-}Hua Li and Hongchao Qin and Qiangqiang Dai and Guoren Wang},
  title   = {{RNSG:} {A} Range-Aware Graph Index for Efficient Range-Filtered Approximate Nearest Neighbor Search},
  journal = {Proc. {VLDB} Endow.},
  volume  = {19},
  number  = {10},
  pages   = {2839--2852},
  year    = {2026}
}

@article{DBLP:journals/corr/abs-2502-13245,
  author  = {Magdalen Dobson Manohar and Taekseung Kim and Guy E. Blelloch},
  title   = {Range Retrieval with Graph-Based Indices},
  journal = {CoRR},
  volume  = {abs/2502.13245},
  year    = {2025}
}

@article{DBLP:journals/pvldb/ChenFWKGZNZ25,
  author  = {Tingyang Chen and Cong Fu and Kun Wang and Xiangyu Ke and Yunjun Gao and Wenchao Zhou and Yabo Ni and Anxiang Zeng},
  title   = {Maximum Inner Product is Query-Scaled Nearest Neighbor},
  journal = {Proc. {VLDB} Endow.},
  volume  = {18},
  number  = {6},
  pages   = {1770--1783},
  year    = {2025}
}

@inproceedings{DBLP:conf/sisap/FigueroaP09,
  author    = {Karina Figueroa and Rodrigo Paredes},
  title     = {Approximate Direct and Reverse Nearest Neighbor Queries, and the k-nearest Neighbor Graph},
  booktitle = {{SISAP}},
  pages     = {91--98},
  year      = {2009}
}

@inproceedings{DBLP:conf/sisap/Iwasaki16,
  author    = {Masajiro Iwasaki},
  title     = {Pruned Bi-directed K-nearest Neighbor Graph for Proximity Search},
  booktitle = {{SISAP}},
  series    = {Lecture Notes in Computer Science},
  volume    = {9939},
  pages     = {20--33},
  year      = {2016}
}

@inproceedings{DBLP:conf/icassp/JegouTDA11,
  author    = {Herv{\'{e}} J{\'{e}}gou and Romain Tavenard and Matthijs Douze and Laurent Amsaleg},
  title     = {Searching in one billion vectors: Re-rank with source coding},
  booktitle = {{ICASSP}},
  pages     = {861--864},
  year      = {2011}
}
\end{document}